\documentclass[
  aps,
  pra,
  reprint,
  longbibliography
]{revtex4-2}

\usepackage{amsmath,amssymb}
\usepackage{physics}        
\usepackage{ragged2e}
\usepackage{graphicx}       
\usepackage{booktabs}       
\usepackage{caption}        
\usepackage{xurl}
\usepackage{hyperref}       

\begin{document}

\title{Engineering Determinism in Quantum Zeno Photonic Gates}

\author{Chitra Madhavi Vadlamani}
\author{Daniel Lopez}
\author{Yuping Huang}
\email{yuping.huang@stevens.edu}
\affiliation{Department of Physics, Stevens Institute of Technology, Hoboken, New Jersey 07030, USA}

\date{\today}

\begin{abstract}
Scalable photonic quantum computing requires deterministic logic operations
between single photons, because only such operations can be scaled into
reliable quantum algorithms without heralding or post-selection. A
controlled-phase gate based on quantum Zeno blockade in a $\chi^{(2)}$
microresonator has been proposed as a promising route, but its operation is
highly sensitive to the input photons: depending on their temporal shapes,
widths, and relative delay, the same device either switches the signal cleanly or leaves the two photons entangled in their temporal modes, and clean switching occupies only a small region of the parameter space. We call the gate deterministic when it needs no heralding or post-selection and leaves no such temporal entanglement. Here we turn this sensitivity into a design
problem. We introduce a design algorithm that takes the parameters of a
resonator as input and returns the input pulse profiles that make the gate
deterministic. The algorithm trains a machine-learning surrogate on exact
two-photon simulations and refines it by active learning, adding simulations where the model predicts
high scores or is uncertain. The surrogate then screens the full parameter space in seconds, and every
candidate it proposes is verified, ranked, and checked for convergence with
the exact simulator. The search needs $23$ times fewer exact simulations and
$30$ times less computation than exhaustive simulation. Applied to a lithium niobate microring, the algorithm finds that,
within a library of eleven pulse shapes, an exponentially rising pump matched
to the time-reversed cavity decay is the best choice, and that the remaining
pulse parameters follow simple rules set by the cavity lifetimes. Because the algorithm needs only the
device parameters as input, it can be applied to other resonators and other
blockade-based gates by retraining the surrogate.
\end{abstract}

\maketitle

\section{Introduction}
\label{sec:intro}

Deterministic two-photon operations lie at the heart of scalable, gate-based
photonic quantum computing, since only they can be chained into long
sequences without heralding or
post-selection~\cite{KLM2001,Raussendorf2001,NielsenChuang2000}.
Realizing them, however, is extremely challenging, because it requires an
optical nonlinearity at the single-photon level. Strong coupling between
photons and atoms or quantum dots in a cavity can provide this
nonlinearity~\cite{Birnbaum2005,Volz2012}, but it demands bulky setups and
cryogenic operation. Linear-optics schemes avoid the need for this nonlinearity through
post-selection or feed-forward~\cite{KLM2001,BrowneRudolph2005}. Such schemes,
however, are inherently probabilistic, and their failure probability
compounds over long circuits. Cross-phase modulation in Kerr media was long
expected to provide a deterministic photon--photon phase gate if the nonlinearity were large enough~\cite{Chuang1995,Lukin2000}. A multimode
analysis later, however, showed that causality forbids a useful phase shift
without significant added noise, even for an arbitrarily large
nonlinearity~\cite{Shapiro2006,GeaBanacloche2010}. A practical single-photon
gate therefore calls for a different mechanism.

\begin{figure}[tb]
\centering
\includegraphics[width=\linewidth]{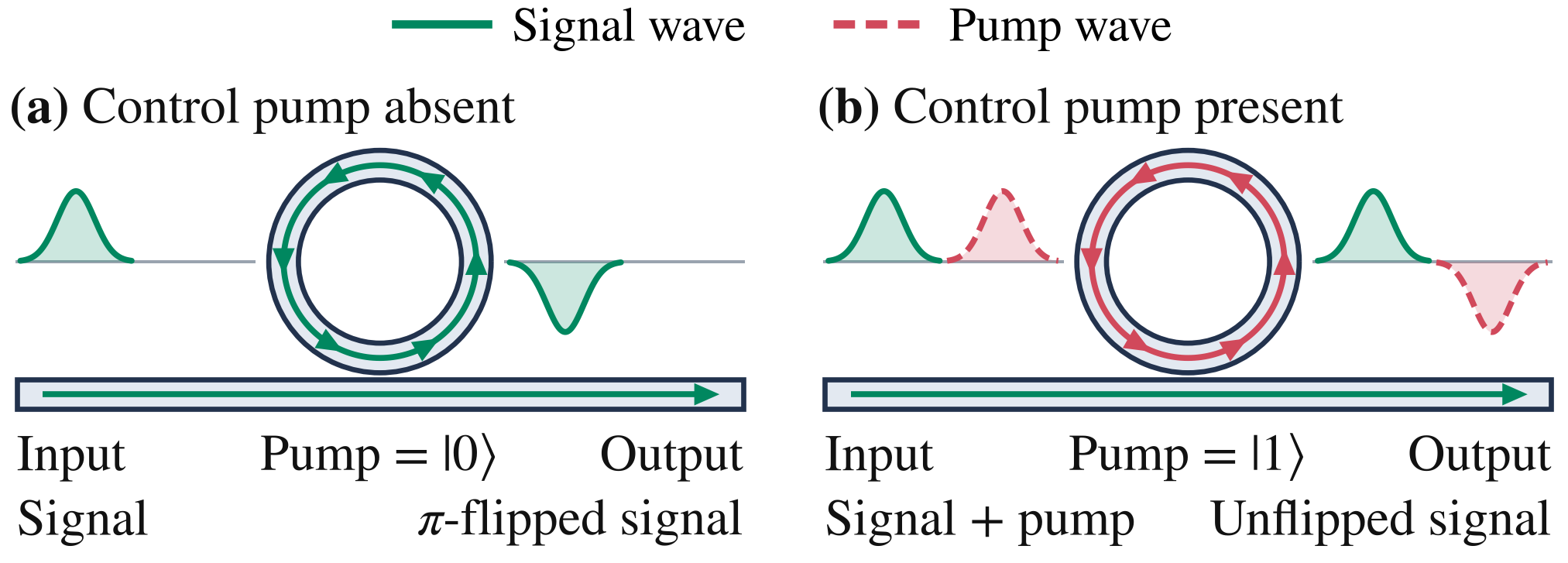}
\caption{\label{fig:gateschematic}\justifying
Operation of the QZB C-Phase gate. (a) With the
control pump absent, the signal enters the microring and exits with a $\pi$
phase shift. (b) With the pump present, the blockade keeps the signal out of
the ring, so it exits unchanged.}
\end{figure}

In contrast, quantum Zeno blockade (QZB) offers a promising way
forward~\cite{Misra1977,Itano1990,HuangMoore2008,HAK2010,HuangKumar2012PRL,HuangKumar2012JSTQE}.
When the nonlinear coupling is strong, a single photon occupying a cavity mode
prevents further photons from coupling into that mode. The $\chi^{(2)}$
interaction thus acts as a continuous measurement that freezes the coupling
dynamics, and the two photons interact without either being
absorbed~\cite{Elitzur1993,Kwiat1995,HuangKumar2010OL}. The blockade has been
observed both in bulk optics~\cite{McCusker2013,Strekalov2014} and on
chip~\cite{Chen2017,Guo2018,Li2024,Liu2025}. It has also been proposed as the
basis of a controlled-phase (C-Phase) gate between single photons in a
$\chi^{(2)}$ microresonator~\cite{PhysRevLett.110.223901}. Among candidate implementations, thin-film lithium niobate microrings, which
combine a strong $\chi^{(2)}$ nonlinearity with high quality
factors~\cite{Boyd2020,Zhu2021,Lin2020,Chen2019Optica,Lu2019Optica,Chen2021PRApplied,Ma2020PRL,Gao2022},
provide a favorable platform for this and other photon--photon gates. The gate's
operation is illustrated in Fig.~\ref{fig:gateschematic}. Without the control
pump, the signal photon couples into the ring and exits with a $\pi$ phase
shift. With the pump present, the potential for sum-frequency generation (SFG)
keeps the signal out of the ring, so the signal exits with its phase
unchanged.

This gate, however, does not always operate as a clean switch. Because the
blockade is effective only while the pump photon is inside the ring, the
signal can be switched only if it arrives within the cavity lifetime of the
pump. A signal pulse longer than this window is split: part of it is blocked,
and part of it is shifted. Moreover, the time at which the pump photon
occupies the ring is quantum-mechanically uncertain. The two photons therefore
exit entangled in their temporal modes~\cite{Law2000}, the signal no longer carries a definite phase, and the gate fails. This temporal-mode entanglement between the signal and pump pulses is unwanted; it is distinct from the entanglement between qubits that a C-Phase gate is meant to create. Throughout, we call the gate deterministic when it needs no heralding or post-selection and leaves no temporal-mode entanglement, so that the signal leaves as a single pulse with a definite phase. Whether the gate is deterministic thus
depends jointly on the shapes and widths of both pulses and on their relative
delay. Deterministic operating points are rare, and without a
systematic means of locating them, the QZB gate cannot be designed into a
circuit.

In this paper, we propose a design algorithm that overcomes this difficulty.
Its input is the set of resonator parameters---the coupling quality factors of
the signal, pump, and sum-frequency (SF) modes and the SFG rate $\Upsilon$. Its output is a verified recipe for the input pulses: the
temporal shape and width of the signal and the pump, and their relative
delay, chosen such that the gate is deterministic. The algorithm searches a
design space of $306{,}735$ candidate configurations, built from eleven
analytic pulse shapes, a range of widths, and a range of delays. At its core
lies a machine-learning (ML)-accelerated search that proceeds in four steps.
First, a few thousand configurations are simulated exactly with a two-photon
simulator, and an ensemble of tree-based regressors is trained to predict the
gate score from the pulse parameters. Second, the training set is grown by
active learning: in each round, the model nominates configurations it
predicts to be good, configurations on which its members disagree, and
random configurations, and these are simulated and added. Third, the trained
model scores the entire design space in seconds and returns a short
list of candidates. Fourth, every candidate is verified with the exact
simulator, the region around the best candidates is swept exhaustively and
then on a finer local grid, and the best gates are re-simulated at
successively finer grid steps to confirm convergence.

The surrogate therefore only proposes; the exact simulator decides. Every
gate reported here is confirmed and converged independently of the model,
and an independent repeat of the search with a new random seed finds the same
best region. The algorithm requires about $13{,}200$ exact simulations
(about $6$ CPU core-hours), whereas exhaustive exact simulation of the design
space would require $306{,}735$ simulations and about $170$ core-hours. Because it requires only the device
parameters as input, it applies equally to other resonators and to other
blockade-based gates. 

Applied to a lithium niobate microring, the algorithm yields three main
results. First, the pump shape is critical. Within the eleven-shape library, an exponentially rising pump is not merely one viable choice~\cite{PhysRevLett.110.223901} but the only one that reaches high scores: every gate with $G_1 > 0.8$ that we simulated uses it, and the best symmetric pump, refined as finely as the rising pump, reaches only $G_1 = 0.68$. The reason is that a photon leaks out of a cavity as a
decaying exponential, so only its time-reversed replica enters the cavity
completely and resides there at one definite time~\cite{Cirac1997}. Second,
once the pump takes this shape, the remaining parameters follow simple design
rules set by the cavity lifetimes. The pump should rise over about one pump
lifetime, which makes it the time-reversed cavity mode, the signal should last
$1.3$ to $2.7$ signal lifetimes ($0.6$ for an exponentially rising signal),
and the delay should lie in a window about a quarter of a pump lifetime wide. Because these rules are expressed in lifetimes rather than in fixed durations, they transfer to other resonators of the same type that share the values of $\Upsilon\tau_{\mathrm{s}}$, $Q_{\mathrm{p}}/Q_{\mathrm{s}}$ and $Q_{\mathrm{f}}/Q_{\mathrm{s}}$; for picosecond pulses this requires $\Upsilon \approx 6\times10^{11}\,\mathrm{s^{-1}}$, a thousand times the value assumed here. Third, the designed gates switch the signal cleanly. The best gates return the signal with a fidelity of $0.976$--$0.997$ and leave the photons nearly unentangled in time ($|a_1|^2 = 0.96$--$0.97$), so that the remaining imperfections come from the pump-off path and from SF loss. A realistic device adds three requirements, which we quantify: $\Upsilon\tau_{\mathrm{s}} \gtrsim 2.5$, an intrinsic quality factor $Q^{\mathrm{i}} \gtrsim 100\,Q^{\mathrm{c}}_{\mathrm{p}}$, and signal and pump lasers held within about $0.07$ linewidths of their resonances.

Together, these results turn the QZB gate from a single demonstrated operating
point into a gate that can be engineered by design. For a given resonator,
they specify which pulses to prepare and how to time them, so that the gate
acts deterministically. This is precisely what photonic quantum circuits
demand. Such circuits run as long sequences of two-qubit gates, in which an
entangling or probabilistic gate must be heralded or post-selected at a cost
that compounds with every step. A deterministic gate, by contrast, acts
identically on every run, which is the first requirement for chaining it into
a circuit. The present approach therefore offers a practical route toward
scalable photonic logic based on QZB.

The remainder of this paper is organized as follows. Section~\ref{sec:gate} describes the gate, the origin of pump--signal entanglement, and the measures of determinism, and illustrates the deterministic and entangling regimes with two examples. Section~\ref{sec:space} defines the design space,
the exact two-photon simulator, and the single-gate figure of merit.
Section~\ref{sec:ml} presents the design algorithm.
Section~\ref{sec:results} reports the deterministic gates that the algorithm
finds, analyzes how each pulse parameter affects the score, and expresses the
resulting design rules in units of the cavity lifetimes.
Section~\ref{sec:conclusion} summarizes the results and discusses the
remaining steps toward an experiment and toward cascading the gate. The
equations of motion are derived in Appendix~\ref{app:eom-cphase}, and the
ML surrogate is detailed in Appendix~\ref{app:ml}.

\section{Quantum Zeno Blockade Controlled-Phase Gate}
\label{sec:gate}

Each qubit is encoded in the presence or absence of a single photon in its pulse: the pump photon is the control, and the signal photon is the target. The gate applies a $\pi$ phase to the signal unless the pump is present, which is a C-Phase gate up to a fixed single-qubit phase on the signal.

\begin{figure}[tb]
\centering
\includegraphics[width=\linewidth]{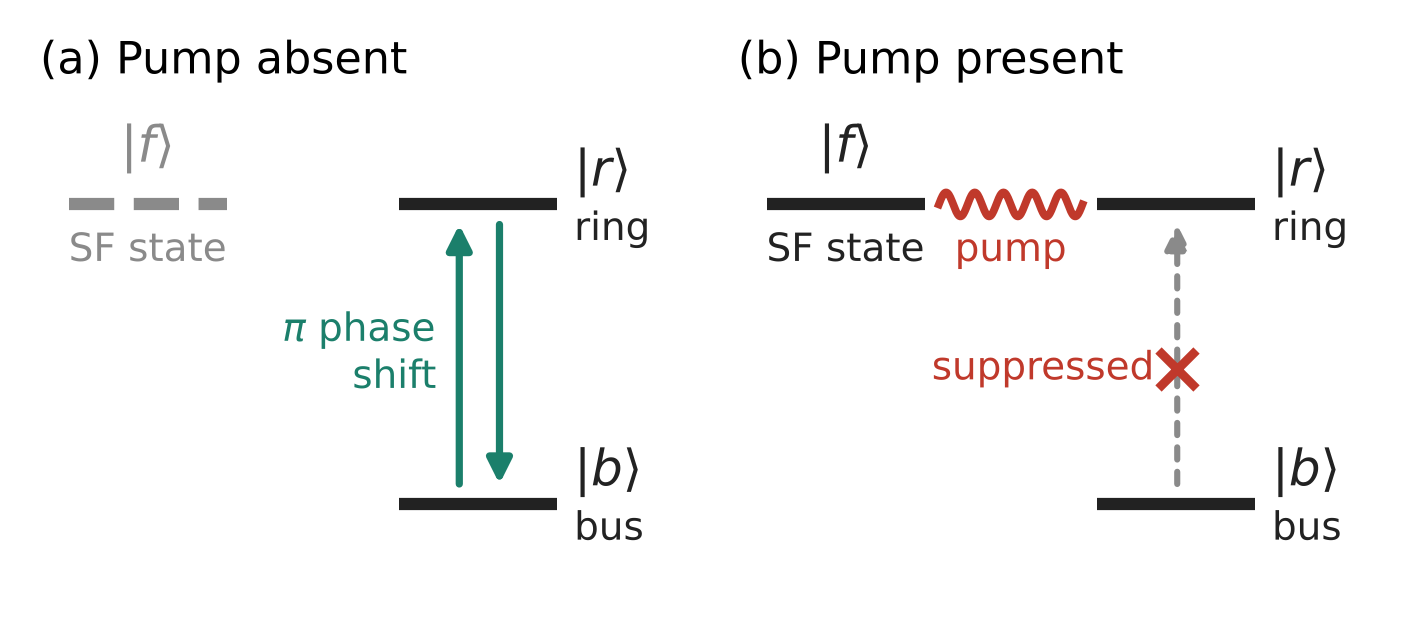}
\caption{\label{fig:threestate}\justifying
Three-state picture of QZB. (a) Without the pump, the signal couples from the bus, $\ket{b}$, into the ring, $\ket{r}$, and back, and leaves with a $\pi$ phase shift. (b) With the pump, $\ket{r}$ is coupled to the SF state $\ket{f}$. This suppresses the transition $\ket{b} \to \ket{r}$, and the signal leaves unshifted.}
\end{figure}

The gate relies on the quantum Zeno effect, which can be understood with a three-state picture (Fig.~\ref{fig:threestate}). The signal photon starts on the bus, in the state $\ket{b}$. Left undisturbed, it couples into the ring, state $\ket{r}$, and back out to the bus; on resonance this round trip returns it to $\ket{b}$ with a $\pi$ phase shift. To suppress this evolution, we apply a pump that couples $\ket{r}$ to a third state, $\ket{f}$, the SF photon produced by SFG~\cite{Boyd2020} between the signal and the pump, so that $\ket{f}$ is accessible only when the pump is present. A strong coupling to $\ket{f}$ continuously monitors whether the signal has entered the ring. This monitoring suppresses the transition $\ket{b} \to \ket{r}$, so the signal stays on the bus and leaves without the $\pi$ shift. In this way,
the pump acts as a continuous measurement that freezes the evolution of the
signal state~\cite{Joos1984,HuangMoore2008,HAK2010}. This is the quantum Zeno
effect, in which quantum measurement suppresses unitary
evolution~\cite{Misra1977,Itano1990}.

\subsection{Origin of pump--signal entanglement}
\label{subsec:entanglement}

The blockade works only while the pump photon is inside the ring. The signal
must therefore reach the ring and fully pass it while the pump photon is still
inside. The pump photon does not stay in the ring for long: it leaks back out
after a time of the order of the cavity lifetime. This causes a problem, because
different parts of the signal pulse reach the ring at different times. The front
of the signal pulse may arrive after the pump photon has entered the ring, so it
is blocked and keeps its phase. The rest of the signal pulse may arrive after
the pump photon has left the ring, so it passes through the cavity and gets the
$\pi$ shift. One signal pulse is therefore split: part of it is unshifted and
part of it is shifted. This is entanglement in time. It
is unwanted because the signal no longer comes out as a clean pulse that is
either unchanged or shifted by $\pi$. Instead, it comes out as a superposition of partly shifted pulses.

\subsection{Schmidt weight and signal fidelity as measures of determinism}
\label{subsec:fom}

We measure the entanglement with the Schmidt
decomposition~\cite{NielsenChuang2000,Law2000} of the two-photon
output state, as in Ref.~\cite{PhysRevLett.110.223901},
\begin{equation}
  \begin{gathered}
  |\Psi_{\mathrm{out}}\rangle = \sum_{n=1}^{\infty} a_n\,|nn\rangle , \\
  |a_1| \ge |a_2| \ge \cdots , \qquad \sum_{n} |a_n|^2 = 1 ,
  \end{gathered}
  \label{eq:schmidt}
\end{equation}
where $|nn\rangle$ is the $n$th pair of matching signal and pump output
modes. The Schmidt coefficients $a_n$ are ordered
by magnitude; their phases can be absorbed into the modes without changing
any of the quantities used below, which depend only on $|a_n|$. The
probability that the photons occupy the $n$th pair is $|a_n|^2$. If a single
pair carries all the weight, i.e., $|a_1|^2 = 1$, the photons are not
entangled. If the weight is spread over several pairs, they are entangled.

A second quantity checks that the signal is switched as intended. It is the
fidelity between the input signal pulse $\psi_{\mathrm{s}}$ and the first
output signal mode $\psi_{\mathrm{s}1}$,
\begin{equation}
  F_{\mathrm{s}} = \left|\langle \psi_{\mathrm{s}} | \psi_{\mathrm{s}1} \rangle\right|^{2} .
  \label{eq:fidelity}
\end{equation}
A near-unity $|a_1|^2$ together with a near-unity $F_{\mathrm{s}}$ signifies high-performance switching when the pump is on. As in Eq.~\eqref{eq:oon} below, the overlap is
maximized over a time shift of $\psi_{\mathrm{s}}$; $F_{\mathrm{s}}$ is a
diagnostic and not a separate factor of $G_1$.

\subsection{Deterministic and entangling regimes}
\label{subsec:examples}

Two examples show how the input pulses decide whether the gate is
deterministic. Both use the parameters of
Ref.~\cite{PhysRevLett.110.223901}; they differ in the shape and width of the pulses, in their delay, and in the signal coupling.

\begin{figure}[tb]
\centering
\includegraphics[width=\linewidth]{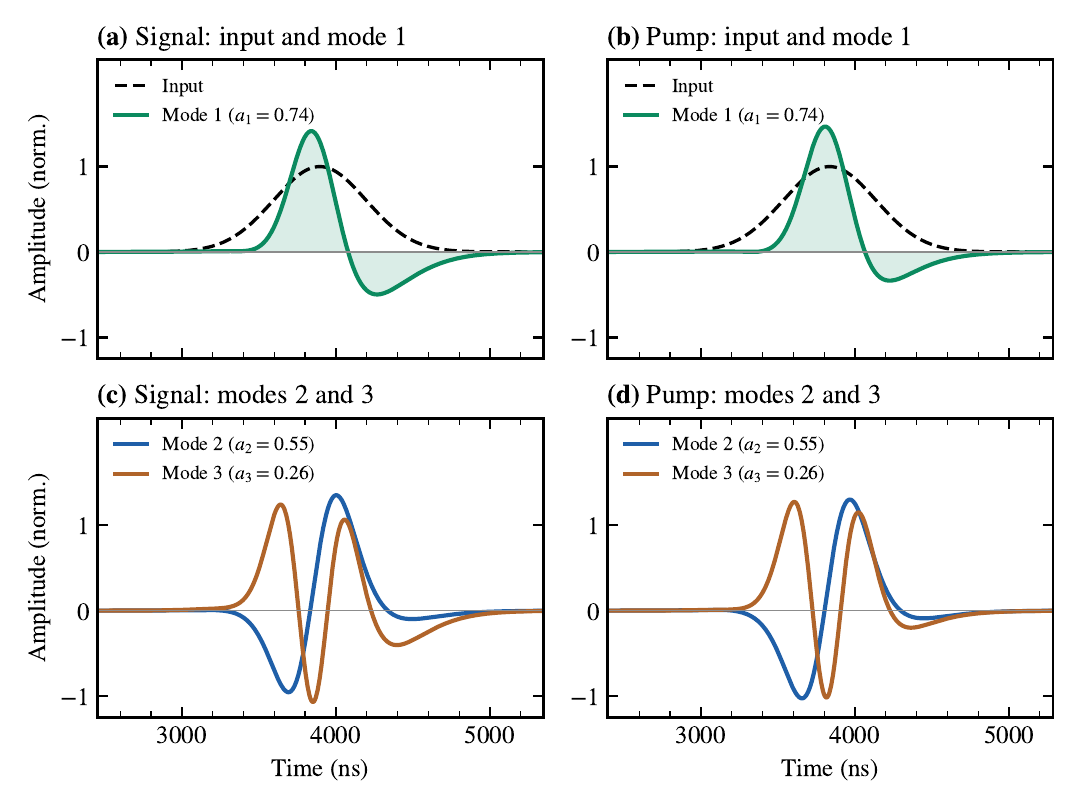}
\caption{\label{fig:fig3}\justifying
Gaussian pulses: entangled output. (a, b) Signal and pump inputs (dashed)
and first Schmidt modes ($|a_1| = 0.74$). (c, d) Second and third Schmidt
modes ($|a_2| = 0.55$, $|a_3| = 0.26$). The weight is spread over several modes ($8\%$ lies in pairs beyond the third), so the photons are entangled.}
\end{figure}

\noindent Consider first a signal and a pump that are both Gaussian, each $500$\,ns wide
(intensity FWHM) and separated by $60$\,ns. The pump photon stays in the ring
for only about one cavity lifetime, $\tau_{\mathrm{p}} = 82$\,ns, about six
times shorter than the pulse. The pump photon is therefore inside the ring for only a small part of the signal pulse, and because the photon may enter at any time within
its $500$\,ns envelope, that part is not fixed. Each possible entry time blocks
a different section of the signal and lets the rest acquire the $\pi$ shift.
The signal's output shape thus depends on when the pump photon was inside the
ring, which is the time entanglement of Sec.~\ref{subsec:entanglement}. The
output weight spreads over several mode pairs (Fig.~\ref{fig:fig3}:
$|a_1| = 0.74$, $|a_2| = 0.55$, $|a_3| = 0.26$, with the remaining $8\%$ of the weight in higher pairs), so that $|a_1|^2 \approx 0.55$, and
the signal no longer carries a definite phase.

\begin{figure}[tb]
\centering
\includegraphics[width=\linewidth]{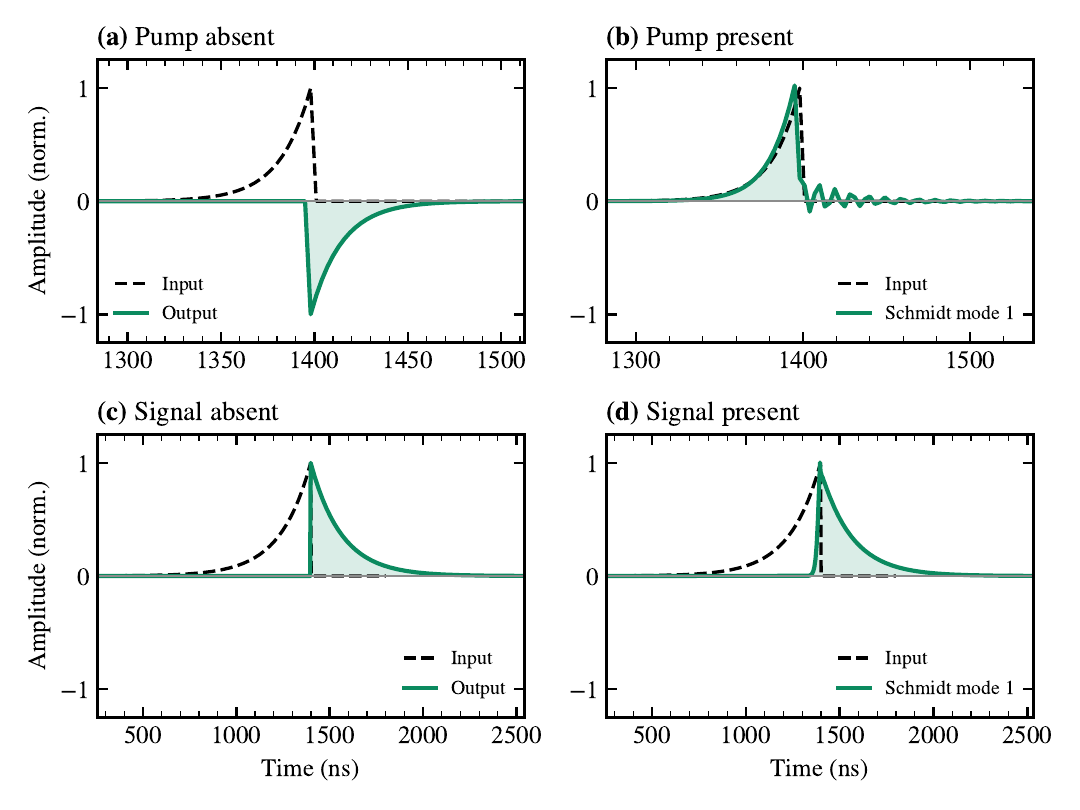}
\caption{\label{fig:fig4}\justifying
Exponentially rising pulses: deterministic output. (a) Pump off: the signal
returns $\pi$-shifted. (b) Pump on: the first signal Schmidt mode matches the
input, unshifted. (c) Pump output without the signal. (d) First pump Schmidt mode with the signal. Dashed lines show the inputs. The small oscillation after the peak in (b) has a period of about $10$\,ns, close to $2\pi/\Upsilon = 10.3$\,ns, and appears at the same times for $dz = 3$ and $1.5$\,ns. It is physical: it is the Rabi oscillation between the signal--pump pair and the SF photon, for the small part of the signal that still enters the ring.}
\end{figure}

The entanglement disappears once the timing uncertainty is removed. Consider
next a signal and a pump that both rise exponentially, so that each pulse is
the time-reversed copy of the decay of its cavity mode~\cite{Cirac1997}. A
pulse of this shape enters the ring completely before it starts to leak out,
so the whole pump photon is inside the ring at one definite moment rather than
over a spread of times. In addition, the signal coupling is made stronger
($Q^{\mathrm{c}}_{\mathrm{s}} = 10^{7}$ instead of $10^{8}$), which shortens
the signal lifetime and allows a shorter signal pulse. With both pulses peaking at the same time, this short signal passes the ring while almost the entire pump photon is inside. Every part of the signal then meets the pump, the whole signal is
blocked in the same way, and nothing in its output depends on when the pump
photon entered. The first output mode matches the input signal with a
fidelity of $F_{\mathrm{s}} = 0.96$, and the photons occupy this mode pair with probability
$|a_1|^2 = 0.93$ (Fig.~\ref{fig:fig4}), up from $0.55$ for the Gaussian pulses.

These two examples show that three properties of the input decide whether the gate is deterministic: the pulse shapes, the pulse widths, and the delay
between the pulses. These quantities define the $306{,}735$ configurations
that we study in Sec.~\ref{sec:space}. We rank them by the single-gate score
$G_1$ (Eq.~\eqref{eq:g1}), which contains the Schmidt weight $|a_1|^2$
(Eq.~\eqref{eq:schmidt}).

\section{Design Space, Simulation, and Figure of Merit}
\label{sec:space}

\begin{figure}[tb]
\centering
\includegraphics[width=\linewidth]{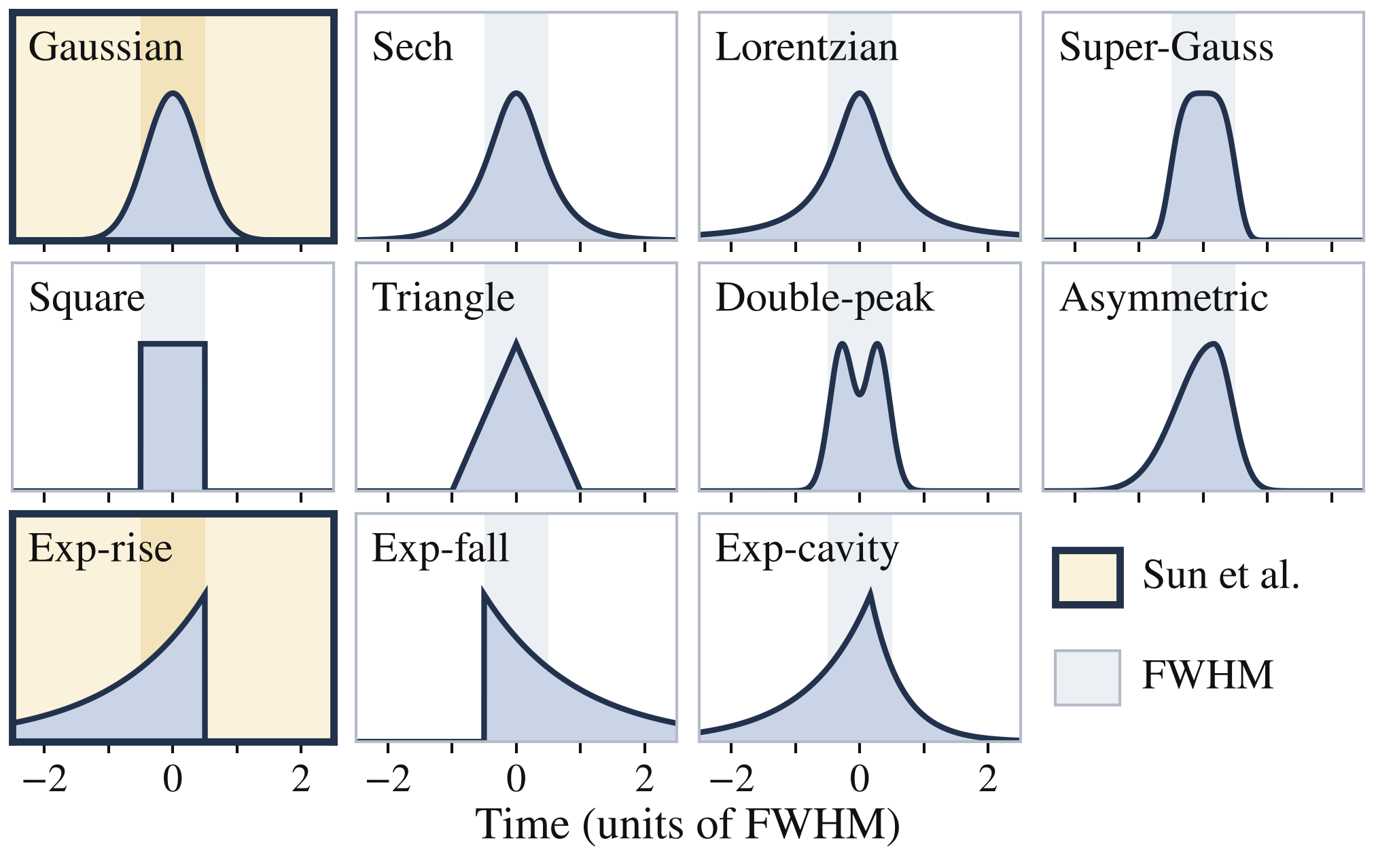}
\caption{\label{fig:pulselibrary}\justifying
Pulse-shape library: eleven analytic families used for both the signal
and the pump. All shapes are drawn with the same intensity FWHM (shaded band) and
unit peak. The Gaussian and exponentially rising pulses (highlighted) are those used by Sun
\textit{et al.}~\cite{PhysRevLett.110.223901}. The exponentially rising pulse is the time-reversed
cavity-leakage mode that couples maximally into a resonator~\cite{Cirac1997}.}
\end{figure}

A configuration is a choice of five parameters: the shape and the width of the
signal pulse, the shape and the width of the pump pulse, and the delay between
the two pulses. Both pulses are drawn from a library of $11$ analytic shape
families (Fig.~\ref{fig:pulselibrary}). Each shape is set by a width parameter $w$. We quote widths as the full width
at half maximum of the intensity $|\psi(t)|^2$, $\mathrm{FWHM} = c\,w$, with
$c = 0.71$ (Gaussian), $0.67$ (sech), $0.84$ (super-Gaussian), $0.64$
(Lorentzian), $0.59$ (triangle), $1.00$ (square), $0.50$ (exponentially rising
and falling), $1.00$ (cavity-like exponential), $0.63$ (asymmetric) and $1.02$
(double peak). For an exponentially rising pulse we also give the intensity
rise time $T = \mathrm{FWHM}/\ln 2$, over which the intensity grows by a factor
$e$; the pulse matched to a cavity of lifetime $\tau$ has $T = \tau$. The delay
is measured between the pulse centers, which for every shape except the square
and double-peak pulses is the position of the peak, and a positive delay means that the pump arrives before the signal. For the exponentially rising pulse the peak lies at the sharp trailing edge, and its intensity centroid lies one rise time $T$ earlier; for the best gate of Sec.~\ref{sec:results} the delay of $5$\,ns between peaks corresponds to a pump that leads the signal by about $88$\,ns between centroids.

Table~\ref{tab:grid} lists the range of each parameter.

\begin{table}[tb]
  \centering
  \caption{The configuration grid, in the width parameter $w$; the intensity
  FWHM is $c\,w$ (Sec.~\ref{sec:space}).}
  \label{tab:grid}
  \begin{tabular}{lcc}
    \hline
    Parameter & Range & Number of values \\
    \hline
    Signal width $w_{\mathrm{s}}$ & 5--400\,ns & 15 \\
    Pump width $w_{\mathrm{p}}$ & 50--2000\,ns & 13 \\
    Delay & $-25$ to $600$\,ns & 13 \\
    \hline
        Total & & $306{,}735$ \\
    \hline
  \end{tabular}
\end{table}

The grid values are $w_{\mathrm{s}} = 5$, $8$, $10$, $15$, $20$, $30$, $40$, $50$, $60$, $80$, $100$, $150$, $200$, $300$ and $400$\,ns; $w_{\mathrm{p}} = 50$, $60$, $75$, $100$, $125$, $150$, $200$, $300$, $400$, $600$, $800$, $1200$ and $2000$\,ns; and delays of $-25$, $0$, $10$, $20$, $35$, $50$, $65$, $80$, $100$, $150$, $200$, $300$ and $600$\,ns. Random training configurations are instead drawn from continuous ranges (Appendix~\ref{app:ml}).

\subsection{Exact two-photon simulation}
\label{subsec:simulator}

For one configuration, the simulator propagates the joint two-photon state of
the signal and the pump through the resonator and the SF interaction,
with no single-mode or mean-field approximation, following the
waveguide--cavity model of
Refs.~\cite{PhysRevLett.110.223901,ShenFan2009,HAK2010,ChinHo1998}. The joint amplitude is stored on
a two-dimensional space-time grid, one axis for each photon, so the memory grows
quadratically with the number of grid points. The grid step $dz$ is the only numerical parameter that we vary; the simulated time window is set for each configuration from the pulse widths, the delay and the pump lifetime, so that both photons have left the ring by its end. The equations
of motion are derived in Appendix~\ref{app:eom-cphase}.
Table~\ref{tab:device} lists the device parameters; exceptions are stated where they occur. The
resonator has no intrinsic loss, so each $Q$ is a coupling quality factor and
$\tau_\mu = Q^{c}_\mu/\omega_\mu$ is the photon lifetime of mode $\mu$.

\begin{table}[tb]
\centering
\caption{Device parameters used in all simulations unless stated otherwise: the Gaussian example of Sec.~\ref{subsec:examples} uses $Q^{c}_{\mathrm{s}} = 10^{8}$, and Sec.~\ref{sec:results} varies the quality factors and $\Upsilon$.}
\label{tab:device}
\begin{tabular}{ll}
\hline
Quantity & Value \\
\hline
Signal and pump wavelength & $1550$\,nm \\
SF wavelength & $775$\,nm \\
$Q^{c}_{\mathrm{s}}$ ($\tau_{\mathrm{s}}$) & $10^{7}$ ($8.2$\,ns) \\
$Q^{c}_{\mathrm{p}}$ ($\tau_{\mathrm{p}}$) & $10^{8}$ ($82$\,ns) \\
$Q^{c}_{\mathrm{f}}$ ($\tau_{\mathrm{f}}$) & $10^{8}$ ($41$\,ns) \\
SFG rate $\Upsilon$ & $6.1\times10^{8}\,\mathrm{s^{-1}}$ \\
$\Upsilon\tau_{\mathrm{s}}$ & $5.0$ \\
Detuning & $0$ (all modes) \\
Intrinsic loss & none \\
\hline
\end{tabular}
\end{table}

\begin{figure}[tb]
\centering
\includegraphics[width=\linewidth]{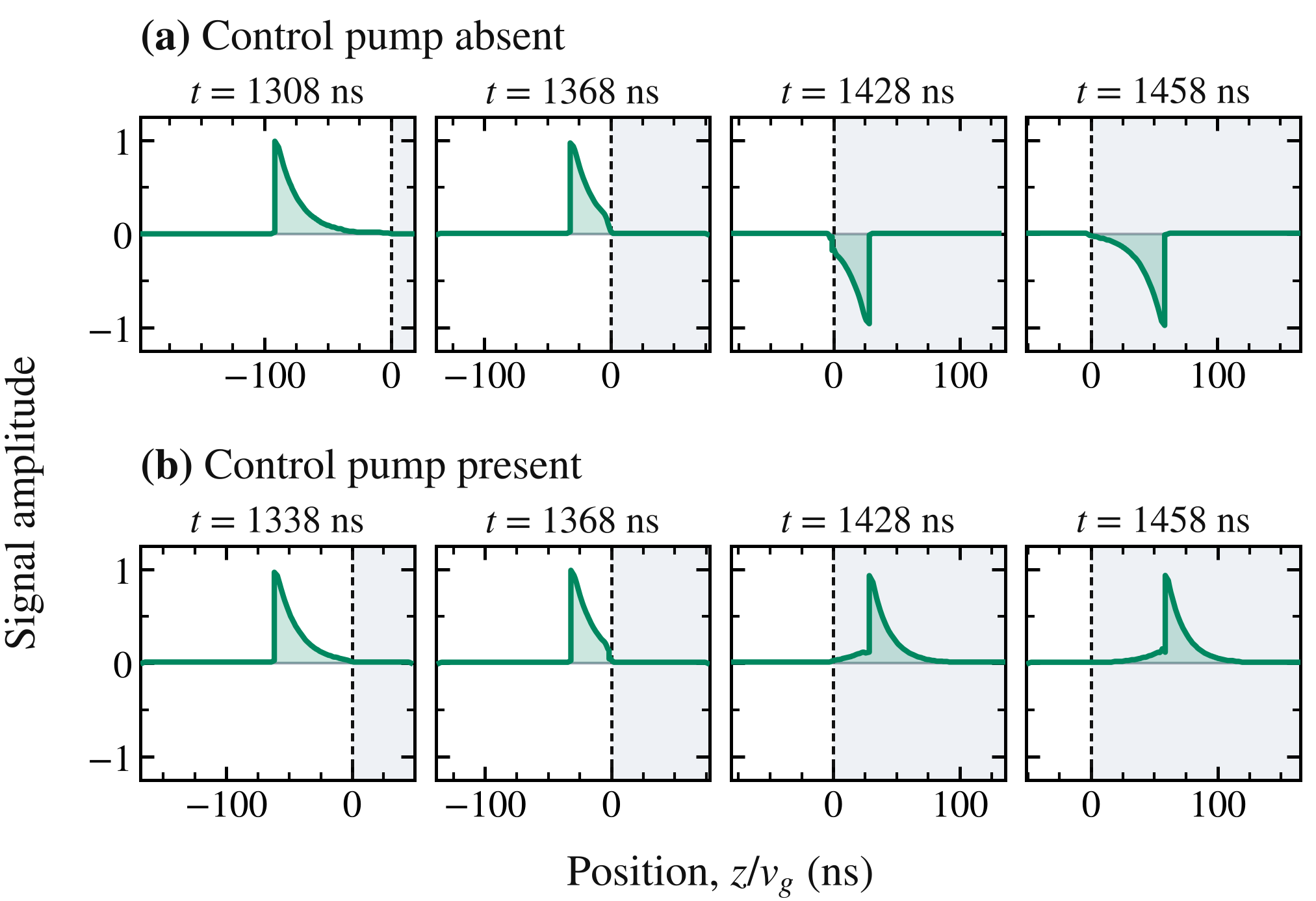}
\caption{\label{fig:pulsepropagation}\justifying
 Snapshots of the signal amplitude near the coupling point (dashed line, $z = 0$) at four times. (a) With the pump absent, the signal enters the ring and returns with a $\pi$ phase. (b) With the pump present, the signal is kept out of the ring and passes the coupler unchanged. The shaded region marks the resonator side.}
\end{figure}

Each run launches the two input pulses and returns the outputs for three cases:
both photons present (pump on), the signal alone (pump off), and the pump alone (signal off). Figure~\ref{fig:pulsepropagation} shows the signal near the coupler in the first two cases.

\subsection{Single-gate figure of merit}
\label{subsec:scores}

A C-Phase gate can fail in four ways, each of which lowers its fidelity. Table~\ref{tab:failures} lists each failure and the quantity
that detects it.

\begin{table}[tb]
  \centering
  \caption{The four failure modes of the gate and the scores that detect them.}
  \label{tab:failures}
  \begin{tabular}{ll}
    \hline
    Failure & Detected by \\
    \hline
    Photon destroyed by SF conversion & $P_{\mathrm{exit}}$ \\
    Signal and pump left entangled & $|a_1|^2$ \\
    Conditional $\pi$ shift not applied & $F_{\mathrm{CZ}}$ \\
    Pulse shape distorted & $F_{\mathrm{CZ}}$ \\
    \hline
  \end{tabular}
\end{table}

The first quantity, $P_{\mathrm{exit}}$, is the probability that both photons
leave the resonator on the bus. The remaining probability,
$1 - P_{\mathrm{exit}}$, is that of the signal and pump being converted into an
SF photon, which removes them from the gate~\cite{HuangKumar2010OL,HAK2010}.
The second quantity, $|a_1|^2$, is the weight of the first Schmidt pair of the
two-photon output, defined in Eq.~\eqref{eq:schmidt}; it equals $1$ when the
photons leave unentangled and decreases as the weight spreads over further
pairs. The third quantity tests whether the signal is switched correctly. It
is the coherent C-Phase fidelity,
\begin{equation}
  F_{\mathrm{CZ}} = \left| \frac{1}{2}\left( o_{\mathrm{on}} - o_{\mathrm{off}} \right)
  \right|^{2} ,
  \label{eq:fcz}
\end{equation}
in which $o_{\mathrm{on}}$ and $o_{\mathrm{off}}$ are complex overlaps between
the actual output of the gate and its ideal output, with the pump present and
absent, respectively. The magnitude of each overlap lies between $0$ and $1$
and measures how closely the output pulse matches the ideal shape; its phase
is the phase that the signal has acquired.

With the pump on, the ideal output is the signal transmitted unchanged and the
pump leaving as it would if sent alone. The corresponding overlap is
\begin{equation}
  \begin{split}
  o_{\mathrm{on}} = \max_{\tau}\, \frac{1}{N_{\mathrm{on}}}
  \iint & \psi_{\mathrm{s}}^{\mathrm{in}*}(t_{\mathrm{s}}-\tau)\,
  \phi_{\mathrm{p}}^{\mathrm{alone}*}(t_{\mathrm{p}}) \\
  & \times \phi_{\mathrm{sp}}^{\mathrm{out}}(t_{\mathrm{s}},t_{\mathrm{p}})\,
  dt_{\mathrm{s}}\,dt_{\mathrm{p}} ,
  \end{split}
  \label{eq:oon}
\end{equation}
with the normalization $N_{\mathrm{on}} = \|\psi_{\mathrm{s}}^{\mathrm{in}}\|\,
\|\phi_{\mathrm{p}}^{\mathrm{alone}}\|\,\|\phi_{\mathrm{sp}}^{\mathrm{out}}\|$.
Here $t_{\mathrm{s}}$ and $t_{\mathrm{p}}$ are the times at which the signal
and the pump photon pass a fixed observation point on the bus after leaving
the resonator, and $\phi_{\mathrm{sp}}^{\mathrm{out}}(t_{\mathrm{s}},t_{\mathrm{p}})$
is the joint two-photon output amplitude, i.e., the amplitude $\phi_{\mathrm{sp}}$ of
Appendix~\ref{app:eom-cphase} once both photons have left the ring. The
output is compared with a product of two reference pulses: the input signal
pulse $\psi_{\mathrm{s}}^{\mathrm{in}}(t)$, which is what an unshifted signal
should look like, and $\phi_{\mathrm{p}}^{\mathrm{alone}}(t)$, the output pump
pulse obtained when the pump is sent without a signal, which is what an
undisturbed pump should look like. The norm
$\|f\| = \left( \int |f|^2 \right)^{1/2}$ is taken over all time arguments of
$f$. Dividing by the norms bounds $|o_{\mathrm{on}}|$ by $1$ and removes the
probability lost to SF conversion, so that this loss is counted
only once, through $P_{\mathrm{exit}}$. Finally, $\tau$ is a time shift
applied to the reference signal. The resonator delays the signal by an
amount that depends on the pulse shape and width, so the output does not
arrive at the same time as the input. Maximizing over $\tau$ aligns the
reference with the output, so that $o_{\mathrm{on}}$ measures differences in
shape and phase rather than in arrival time. The maximum is taken in
magnitude, and the complex value at the optimal shift is kept, so that the
phase of the output is retained. 

With the pump off, the ideal output is the signal pulse returned with a
$\pi$ phase, and the corresponding overlap is
\begin{equation}
  o_{\mathrm{off}} = \max_{\tau,\,\sigma=\pm1}\, \frac{1}{N_{\mathrm{off}}}
  \int \psi_{\mathrm{s}}^{\mathrm{in}*}(\sigma t-\tau)\,
  \phi_{\mathrm{s}}^{\mathrm{off}}(t)\,dt ,
  \label{eq:ooff}
\end{equation}
where $t$ is the time at which the signal passes the same observation point,
$\phi_{\mathrm{s}}^{\mathrm{off}}(t)$ is the output signal pulse obtained when
the signal is sent without a pump,
$N_{\mathrm{off}} = \|\psi_{\mathrm{s}}^{\mathrm{in}}\|\,\|\phi_{\mathrm{s}}^{\mathrm{off}}\|$,
and $\tau$ and the norms are defined as for Eq.~\eqref{eq:oon}. The sign $\sigma = +1$ selects the forward and
$\sigma = -1$ the time-reversed input pulse as the reference. Both are needed
because, without the pump, the signal enters the resonator and leaks back
out, and the shape in which it returns depends on the input. A pulse much
longer than the signal lifetime returns nearly unchanged in shape, only
delayed, and therefore matches the forward reference. An exponentially
rising pulse, which is matched to the cavity, is absorbed completely and
re-emitted as a decaying exponential, i.e., as its own time-reversed
copy~\cite{Cirac1997}, and therefore matches the time-reversed reference.
Other shapes return partly distorted. We use whichever reference overlaps more, so that both limiting cases are scored fairly, and any remaining distortion lowers $|o_{\mathrm{off}}|$ and is counted as a failure. Because the two overlaps are aligned with different time shifts $\tau$, the carrier phase $e^{i\omega_{\mathrm{s}}\Delta\tau}$ between them depends only on the device and the pulse timing, not on the input state. It is therefore a fixed offset that can be calibrated and removed with a static phase shifter, and it is not included in $F_{\mathrm{CZ}}$.

The phases of the two overlaps, $\phi_{\mathrm{on}} = \arg (o_{\mathrm{on}})$
and $\phi_{\mathrm{off}} = \arg (o_{\mathrm{off}})$, are the phases of the
signal with and without the pump. A perfect gate leaves the signal unchanged
with the pump on and shifts it by $\pi$ with the pump off, so that
$o_{\mathrm{on}} = 1$, $o_{\mathrm{off}} = -1$, and $F_{\mathrm{CZ}} = 1$. When the two
cases give the same output, the pump has no effect and $F_{\mathrm{CZ}} = 0$. The
score for a single gate combines the three quantities of
Table~\ref{tab:failures},
\begin{equation}
  G_1 = P_{\mathrm{exit}}\; |a_1|^2\; F_{\mathrm{CZ}} .
  \label{eq:g1}
\end{equation}
It lies between $0$ and $1$ and equals $1$ only for a gate that loses no photons, leaves the photons unentangled, and shifts the signal phase by exactly $\pi$ without distorting its shape. $G_1$ is a switching score. Because $o_{\mathrm{on}}$ is taken with a product reference, $|o_{\mathrm{on}}|^2 \le |a_1|^2$, so temporal entanglement lowers both $F_{\mathrm{CZ}}$ and $|a_1|^2$ and is penalized more strongly than in a process fidelity.

\section{Design Algorithm}
\label{sec:ml}

Simulating all $306{,}735$ configurations exactly would take about $170$ CPU core-hours. The cost of one simulation grows steeply with the simulated time
window: the joint amplitude is an $S \times S$ array with $S = L/dz$ for a
window of length $L$, so memory grows as $S^2$ and run time as $S^3$
(measured exponent about $3$). We therefore use an ML model to decide which configurations to
simulate, and simulate only those.

The model predicts the gate score $G_1$ from the five pulse parameters. It is
trained on $8{,}317$ exactly simulated configurations, drawn at random and then
extended by active learning toward promising and poorly predicted regions.
In an independent repeat (Appendix~\ref{app:ml}), active-learning points
reach $G_1 > 0.5$ about $30$ times more often than random ones, but
configurations with $G_1 > 0.8$ remain rare in the training set. A
separate set of $1{,}000$ random configurations is never used in training and
measures the accuracy. The model is an ensemble of random-forest~\cite{Breiman2001} and gradient-boosting~\cite{Friedman2001} regressors; their mean is the prediction and their spread is
the uncertainty. On the held-out set it reaches $R^2 = 0.83$ for $G_1$.

\begin{figure}[tb]
\centering
\includegraphics[width=\linewidth]{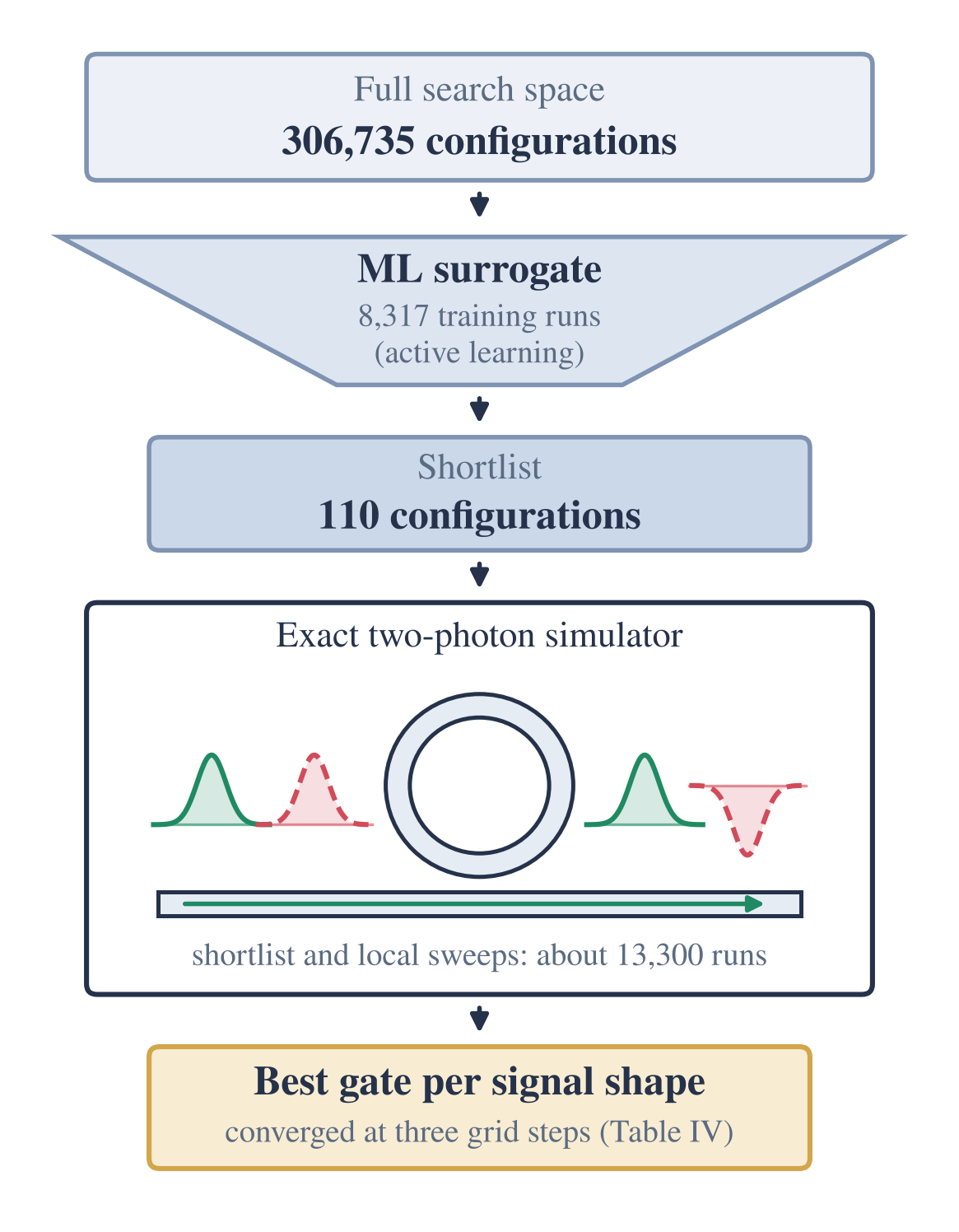}
\caption{\label{fig:pipeline}\justifying
Search pipeline. The ML surrogate screens the full space of $306{,}735$ configurations down to a shortlist. The exact two-photon simulator then verifies the shortlist, and a fine local sweep locates the best gates.}
\end{figure}

The model only proposes candidates; every configuration we report is simulated exactly (Fig.~\ref{fig:pipeline}). The ensemble scores all $306{,}735$ configurations, and we simulate the top $100$ by predicted score and the top $100$ by predicted upper bound, $110$ distinct configurations in total. We add an exhaustive
sweep of $2{,}352$ configurations in six signal--pump family pairs fixed in
advance. Because the grid steps near the optimum are coarse ($10$\,ns in
delay), we finally sweep a finer local grid around the best gates
($1{,}160$ configurations; steps of $0.5$--$2$\,ns in signal FWHM, $6$\,ns in
pump FWHM and $2.5$\,ns in delay), re-run the best gate of each signal shape at
three grid steps to confirm convergence, and confirm that the optimum is flat
with a further $160$ configurations at still finer steps. An independent
repeat with a new random seed and one third of the training data shortlists
$31$ gates with $G_1 > 0.8$, all with an exponentially rising pump, and finds
the same best region.

In total, the search and the fine local sweep use $13{,}169$ exact
simulations and about $6$ CPU core-hours (from run times measured on one
laptop core per simulation), against $306{,}735$ simulations and about
$170$ core-hours for an exhaustive search at the same grid step: $23$ times
fewer simulations and $29$ times less computation. The saving
in computation exceeds the saving in simulations because the surrogate avoids
the long, costly configurations, which never make good gates. The surrogate
itself takes about a minute to train and seconds to score the whole space. Each
simulation needs at most about $0.8$\,GB of memory, as in an exhaustive search. Details of the training data, model and accuracy are given in Appendix~\ref{app:ml}.

The surrogate's role is therefore to find the region that holds good gates, not to rank them: inside that region its predictions are uncorrelated with the exact scores (Appendix~\ref{app:ml}), and the ranking comes from the dense exact sweeps. Because the search covers a fixed library and grid, the gates we report are the best found in the searched space, not a proven global optimum. The saving is modest here, because the best region lies close to the operating point of Ref.~\cite{PhysRevLett.110.223901}. The surrogate matters more where an exhaustive search is not possible: for continuous pulse shapes or with device parameters such as $\Upsilon$ and the quality factors added to the search.

\section{Results}
\label{sec:results}
We first report the best configurations that the search finds and then
explain which parameters make them work. Table~\ref{tab:top10single} lists
the best gate for each signal shape. Every one uses an exponentially rising
pump of $62.5$\,ns FWHM (rise time $90$\,ns, $1.1\,\tau_{\mathrm{p}}$), and the
pump leads or trails the signal by at most $5$\,ns. The best gate, a $5$\,ns
exponentially rising signal with the pump $5$\,ns ahead, reaches
$G_1 = 0.895 \pm 0.003$, with $F_{\mathrm{CZ}} = 0.946$, $|a_1|^2 = 0.958$ and
$P_{\mathrm{exit}} = 0.987$. Symmetric signals of $14$--$22$\,ns FWHM reach
$G_1 = 0.86$--$0.88$; they return a more faithful shape
($F_{\mathrm{s}} \geq 0.99$) but a lower $F_{\mathrm{CZ}}$. The ten best gates
overall are all variants of the best gate, with the signal width changed by at
most $0.25$\,ns, the pump width by at most $2.5$\,ns and the delay by at most
$1$\,ns; they lie within $0.002$ of each other ($G_1 = 0.893$--$0.895$), well
inside the numerical uncertainty, so we list one gate per signal shape. Around the best gate the optimum is flat: changing the
signal width by $\pm 0.25$\,ns or the pump width by $\pm 2.5$\,ns lowers $G_1$
by less than $0.001$, and moving the delay from $5$ to $7.5$\,ns lowers it by
$0.004$.
\begin{table*}[t]
\caption{\label{tab:top10single}Best single gate for each signal shape, after a
  fine local sweep around the search optimum. All pumps are exponentially
  rising; $w_{\mathrm{s}}$ and $w_{\mathrm{p}}$ are here the signal and pump intensity FWHM, not the width parameter $w$ of Table~\ref{tab:grid} (FWHM $= c\,w$; pump rise time $= w_{\mathrm{p}}/\ln 2$), and a positive delay means that the pump arrives first. Values are computed at $dz = 1.5$\,ns; the uncertainty of $G_1$ is half the spread (largest minus smallest value) over $dz = 3.0$, $2.0$ and $1.5$\,ns.
  $F_{\mathrm{s}}$ is the signal fidelity of Eq.~\eqref{eq:fidelity}; the
  blockade is defined in Sec.~\ref{sec:results}.}
\footnotesize
\setlength{\tabcolsep}{4pt}
\centering
\begin{tabular}{clccccccccc}
    \hline
    Rank & Signal shape & $w_{\mathrm{s}}$ (ns) & $w_{\mathrm{p}}$ (ns) & Delay (ns) & $G_1$ & $F_{\mathrm{CZ}}$ & $|a_1|^2$ & $F_{\mathrm{s}}$ & $P_{\mathrm{exit}}$ & Blockade \\
    \hline
    1 & Exponentially rising & $5.0$ & $62.5$ & $5$ & $0.895 \pm 0.003$ &  $0.946$ & $0.958$ & $0.976$ & $0.987$ & $24.5$ \\
    2 & Triangle & $14.1$ & $62.5$ & $-2.5$ & $0.876 \pm 0.001$ &  $0.910$ & $0.970$ & $0.996$ & $0.992$ & $25.3$ \\
    3 & Gaussian & $18.4$ & $62.5$ & $-2.5$ & $0.873 \pm 0.001$ &  $0.908$ & $0.969$ & $0.996$ & $0.992$ & $23.1$ \\
    4 & Super-Gaussian & $21.9$ & $62.5$ & $-2.5$ & $0.859 \pm 0.001$ &  $0.889$ & $0.974$ & $0.997$ & $0.992$ & $26.0$ \\
    5 & Sech & $16.1$ & $62.5$ & $-2.5$ & $0.855 \pm 0.001$ &  $0.895$ & $0.964$ & $0.994$ & $0.992$ & $24.3$ \\
    \hline
  \end{tabular}
\end{table*}

We now analyze which parameters raise or lower the gate score $G_1$. We take the five parameters in turn (pump shape, pump width, signal width, signal shape, and delay) and then the blockade, which separates working gates from failed ones.

\textit{Pump shape.} Every configuration with $G_1 > 0.8$ that we simulated
uses an exponentially rising pump: all $45$ in the search (training data at $dz = 6$\,ns, shortlist and exhaustive sweep at $dz = 4.5$\,ns) and all $31$ in the shortlist of an independent repeat. The best symmetric pump found in a coarse scan, a Lorentzian of $97$\,ns FWHM with a $5$\,ns exponentially rising signal and an $80$\,ns head start, reaches $G_1 = 0.68$. Refining around it as finely as around the rising pump ($797$ configurations at $dz = 4.5$\,ns, in steps down to $0.5$\,ns in signal FWHM, $3.2$\,ns in pump FWHM and $2.5$\,ns in delay, with the best re-run at $dz = 1.5$\,ns) does not raise it: the best refined gate, a Lorentzian of $100$\,ns FWHM with the same signal and an $80$\,ns head start, reaches $G_1 = 0.677$ (spread $0.001$ over $dz = 3$, $2$ and $1.5$\,ns) with $|a_1|^2 = 0.82$. The gap to the rising pump is therefore not an artifact of a coarser search. The reason is how a pulse enters a cavity. A photon leaks out of
a cavity as a decaying exponential, so a rising exponential, the same shape
reversed in time, enters it completely, and the whole pump photon is inside at
one known moment~\cite{Cirac1997}. A symmetric pump starts leaking out before it has fully
entered, so it never fills the cavity. We measure this with the \emph{pump
occupancy}: the probability that the pump photon is inside the ring, averaged over the interval during which the signal intensity at the coupler exceeds $10\%$
of its peak. For the symmetric pumps we tested the occupancy is at most
$77\%$, against $89\%$ for the best gate.

\textit{Pump width.} With a $14$\,ns Gaussian signal and zero delay, $G_1$
rises from $0.58$ for a pump of $25$\,ns FWHM to $0.86$ at $50$--$62.5$\,ns,
then falls to $0.75$ at $100$\,ns. The best pumps rise over $0.9$ to $1.1$ pump
lifetimes ($T = 72$--$90$\,ns, with $\tau_{\mathrm{p}} = 82$\,ns), close to the cavity-matched pulse, whose rise time equals $\tau_{\mathrm{p}}$. The best gate departs slightly from exact matching (pump rise time $1.1\,\tau_{\mathrm{p}}$, signal rise time $0.88\,\tau_{\mathrm{s}}$), but the gain is small: at $dz = 1.5$\,ns, an exactly matched pump gives $G_1 = 0.892$ and an exactly matched signal $G_1 = 0.885$, against $0.895$. The gain from the pump offset is about the size of the numerical uncertainty. The shorter signal gains more because it fits better inside the time the pump is loaded (pump occupancy $0.89$ against $0.86$; see \textit{Signal width}), so we attribute the offsets to this trade-off rather than to a nonlinear shift of the matching condition. A pump much shorter than the lifetime has a spectrum
wider than the cavity linewidth, so part of it cannot enter: only $78\%$ of the
pump is loaded at $25$\,ns, the blockade is $5$, and $|a_1|^2$ drops to $0.82$. A
pump much longer than the lifetime spreads one photon over a time longer than
the photon stays in the cavity. At any moment less of it is inside, the
blockade falls from $49$ to $12$, and the time at which the photon is inside
becomes uncertain again, which lowers $|a_1|^2$ to $0.90$. This is the regime of
the $500$\,ns Gaussian example of Sun
\textit{et al.}~\cite{PhysRevLett.110.223901}, where $|a_1|^2 \approx 0.55$.

\textit{Signal width.} With a $62.5$\,ns pump and zero delay, a Gaussian signal
gives no gate at $3.5$\,ns FWHM ($G_1 = 0.02$), rises to $G_1 = 0.86$ at
$14$\,ns, and falls to $0.75$ at $35$\,ns, because the pump-off and pump-on paths pull in opposite directions.
The pump-off path needs a long signal. The signal lifetime is $8.2$\,ns, and a
signal much shorter than that has a spectrum wider than the cavity linewidth,
so most of it passes the coupler at once without entering and without the $\pi$ phase:
the fidelity of the pump-off output with the ideal flipped pulse rises from
$0.40$ at $3.5$\,ns to $0.85$ at $14$\,ns and $0.99$ at $35$\,ns, and at $3.5$\,ns
the pump-off phase is $0$, so there is no gate at all. The pump-on path needs a
short signal. A longer signal takes longer to pass the coupler, and the pump
begins to leak out before the signal has finished: the pump occupancy during
the signal falls from $0.92$ at $7$\,ns to $0.77$ at $35$\,ns, and $|a_1|^2$
falls from $0.99$ to $0.88$. The optimum, $11$--$22$\,ns, is $1.3$ to $2.7$ signal lifetimes: long enough to enter, short enough to fit inside the pump. An
exponentially rising signal moves the optimum to shorter widths. It is the
time-reversed mode of the signal cavity, so it enters completely even when it
is short (its pump-off fidelity is $0.99$ at $5$\,ns FWHM, where a $7$\,ns
Gaussian reaches only $0.57$), and its best width is $4$--$5$\,ns, a rise time
of $0.7$--$0.9\,\tau_{\mathrm{s}}$.

\textit{Signal shape.} At a width parameter of $20$\,ns (intensity FWHM
$12$--$17$\,ns, depending on shape), a $62.5$\,ns pump and zero delay, the triangle, Gaussian, sech and super-Gaussian signals reach
$G_1 = 0.84$--$0.87$, and $0.86$--$0.88$ after fine tuning of width and delay
(Table~\ref{tab:top10single}). Among symmetric shapes, once the width is
right, the shape matters little as long as the pulse is compact,
because what counts is the fraction of the signal that falls inside the time
the pump is loaded. Shapes fail in recognizable ways. A square pulse fits
inside the pump ($|a_1|^2 = 0.97$), but its sharp edges carry high frequencies
that cannot enter the cavity, so its pump-off fidelity is only $0.66$ and
$G_1 = 0.77$. An exponentially rising signal has its long tail at the front, and this tail arrives before the pump is loaded: at $10$\,ns, $|a_1|^2$ drops to $0.90$
and the pump fills the cavity to only $72\%$ during the signal. Giving the pump a
$5$\,ns head start raises this occupancy from $85\%$ to $89\%$ for a $5$\,ns
exponentially rising signal, which is why the best gate uses a $5$\,ns delay.
With this head start, the rising signal beats every symmetric shape, because
it also enters the cavity completely on the pump-off path. An exponentially falling signal is the cavity's leakage shape itself,
the mirror image of the shape that enters best. Its sharp front meets an empty cavity and passes the coupler without entering, so it is the worst signal ($G_1 = 0.52$) and, for the same
reason, the worst pump~\cite{Cirac1997,Biasi2019}.

\textit{Delay.} With a $14$\,ns Gaussian signal and a $62.5$\,ns pump, $G_1$ is $0.82$, $0.86$ and $0.76$ at delays of $-10$, $0$ and $10$\,ns, and falls to
$0.31$ at $50$\,ns, so the useful window is about $20$\,ns wide, a quarter of
the pump lifetime. If the signal arrives too early, its front reaches the
cavity before the pump has finished entering. The front is shifted, the rest is blocked, and the signal is split: for a $5$\,ns exponentially rising signal,
$|a_1|^2$ falls from $0.94$ at zero delay to $0.86$ at $-10$\,ns. If the pump
arrives too early, it has started to leak out by the time the signal comes: the
pump occupancy during the signal falls from $0.90$ at zero delay to $0.54$ at
$50$\,ns, and $|a_1|^2$ falls from $0.97$ to $0.55$. Both errors split the signal
in time, so both lower $|a_1|^2$. Delay also compensates for the pump shape. A
symmetric pump enters the cavity gradually, so it needs a head start to build up
before the signal arrives: for a Lorentzian pump, the signal fidelity
$F_{\mathrm{s}}$ rises from $0.90$ at zero delay to $0.99$ at $80$\,ns, and with
the best delay every signal--pump shape pair we tested reaches
$F_{\mathrm{s}} \geq 0.98$. Delay cannot, however, make a symmetric pump load at
a definite time. These gates remain partly entangled
($|a_1|^2 \approx 0.80$--$0.84$) and reach at most $G_1 = 0.68$, against $0.895$
for the exponentially rising pump. Delay can correct when the pump arrives, but
only the pump shape fixes when the pump photon is inside.

\textit{Blockade.} We define the blockade as
\begin{equation}
  B = \frac{\max_t P_{\mathrm{s}}^{\mathrm{off}}(t)}{\max_t P_{\mathrm{s}}^{\mathrm{on}}(t)} ,
  \label{eq:blockade}
\end{equation}
where $P_{\mathrm{s}}^{\mathrm{off}}(t)$ is the probability that the signal is
inside the ring at time $t$ when sent alone, and $P_{\mathrm{s}}^{\mathrm{on}}(t)$
the same probability with the pump present; $B = 1$ means the pump has no
effect. The blockade is a threshold rather than a figure of merit. We simulated $155$ configurations spanning the full range of $B$, at $dz = 6$ and $4.5$\,ns with the same result. Of those with $B < 2$, only $9\%$ reach $F_{\mathrm{CZ}} > 0.3$; of those with $2 \le B \le 5$, $83\%$ do, but with a median $|a_1|^2$ of $0.70$; and above $B = 10$, every configuration works as a gate
($F_{\mathrm{CZ}} \ge 0.67$), with a median $|a_1|^2$ of $0.91$. Above about $20$, $F_{\mathrm{CZ}}$ levels
off. The blockade measures how much of the signal still leaks into the cavity
when the pump is on, and that leaked part is the part that gets shifted, so a
small blockade means a split signal. Once the leak is small, the remaining
errors come from elsewhere: the pump-off path limits $F_{\mathrm{CZ}}$ to about $0.9$--$0.95$,
and SF conversion costs about $1\%$ of the photons. A larger
blockade cannot fix either, so it stops raising the score. For the same reason
we report the blockade beside $G_1$ but do not include it in the score.

\textit{Cavity quality factor.} The pulse widths and delays found above are not
fixed numbers: they are set by how long each photon stays in the resonator,
$\tau = Q/\omega$. With $Q_{\mathrm{p}} = 10^{8}$ and
$Q_{\mathrm{s}} = 10^{7}$, the pump stays for $\tau_{\mathrm{p}} = 82$\,ns and
the signal for $\tau_{\mathrm{s}} = 8.2$\,ns. The best gates use a pump whose
rise time is about $\tau_{\mathrm{p}}$, a signal $1.3$ to $2.7$ times
$\tau_{\mathrm{s}}$ long (FWHM; $0.6$ times for an exponentially rising
signal), and a delay inside a window about $\tau_{\mathrm{p}}/4$ wide. These rules follow from a scaling property of the model. The equations of
motion (Appendix~\ref{app:eom-cphase}) contain only three rates: the cavity
decay rates $1/\tau_\mu = \omega_\mu/Q^{c}_\mu$ and the SFG rate $\Upsilon$.
Lowering every quality factor by a factor $s$, raising $\Upsilon$ by $s$, and
shortening every pulse width and delay by $s$ therefore maps each solution
onto another with time running $s$ times faster, and $G_1$, $F_{\mathrm{CZ}}$
and $|a_1|^2$ are unchanged. What fixes the gate are the dimensionless numbers $\Upsilon\tau_{\mathrm{s}}$, $Q_{\mathrm{p}}/Q_{\mathrm{s}}$ and $Q_{\mathrm{f}}/Q_{\mathrm{s}}$ (equivalently $\tau_{\mathrm{p}}/\tau_{\mathrm{s}}$ and $\tau_{\mathrm{f}}/\tau_{\mathrm{s}}$). The rules hold within the model of Appendix~\ref{app:eom-cphase}: a single bus coupled to one ring, triply resonant SFG with zero detuning, no intrinsic loss, and pulses from the eleven-shape library. At
$Q_{\mathrm{p}} = 10^{7}$ and $Q_{\mathrm{s}} = 10^{6}$, the best gate needs a
pump of $6.25$\,ns FWHM and a $0.5$\,ns signal; at $Q_{\mathrm{p}} = 10^{5}$
and $Q_{\mathrm{s}} = 10^{4}$, the lifetimes are $82$\,ps and $8.2$\,ps, and the gate needs a pump with a rise time of about $90$\,ps and a signal of $5$--$22$\,ps, timed within a window of about $20$\,ps, provided that $\Upsilon$ is raised to about $6\times10^{11}\,\mathrm{s^{-1}}$. At such short pulses, effects outside the single-mode model, such as neighboring resonances and the finite phase-matching bandwidth, may also enter. A direct simulation confirms
the scaling: for the best gate of Table~\ref{tab:top10single}, with all
quality factors ten times lower, $\Upsilon$ ten times larger and both pulses
ten times shorter, $G_1$, $F_{\mathrm{CZ}}$ and $|a_1|^2$ agree with the
original to within $0.005$, inside the numerical uncertainty. If $\Upsilon$
is not raised, $\Upsilon\tau_{\mathrm{s}}$ falls tenfold and the gate fails:
the blockade drops from $24$ to $1.8$ and $G_1$ from $0.895$ to $0.29$. The signal must also stay in the resonator much more briefly
than the pump, so $Q_{\mathrm{p}}$ should remain at least ten times $Q_{\mathrm{s}}$.

\textit{Toward a realistic device.} The design above assumes an ideal resonator, so we test the best gate against three departures that matter in practice (detuning at $dz = 3$\,ns, the rest at $dz = 1.5$\,ns). The first is the nonlinear coupling. Varying $\Upsilon$ alone, $G_1$ rises from $0.46$ at $\Upsilon\tau_{\mathrm{s}} = 1$ to $0.79$ at $2.5$, $0.83$ at $3$ and $0.895$ at $5$, and approaches $0.92$ at $\Upsilon\tau_{\mathrm{s}} = 10$, because a stronger coupling deepens the blockade (from $4.6$ to $42$) and reduces SF conversion ($P_{\mathrm{exit}}$ rises from $0.79$ to $0.996$); a gate with $G_1 \approx 0.8$ therefore needs $\Upsilon\tau_{\mathrm{s}} \gtrsim 2.5$. The second is intrinsic loss, which we add with the same quality factor $Q^{\mathrm{i}}$ for all three modes. The switching itself is robust, since $F_{\mathrm{CZ}}$ and $|a_1|^2$ change by less than $0.01$ down to $Q^{\mathrm{i}} = 10^{9}$, but photons are lost. A cavity-matched pump is absorbed while it loads as well as while it decays, so it loses about $2Q^{\mathrm{c}}_{\mathrm{p}}/Q^{\mathrm{i}}$ of its probability, and $G_1$ falls to $0.877$, $0.835$ and $0.728$ at $Q^{\mathrm{i}} = 10^{10}$, $3\times10^{9}$ and $10^{9}$, and to $0.13$ at $10^{8}$, where the pump is critically coupled. Re-optimizing the pulses at $Q^{\mathrm{i}} = 10^{9}$ leaves the optimum where it was, so the design rules hold with loss, but keeping $G_1$ within $0.02$ of its lossless value requires $Q^{\mathrm{i}} \gtrsim 100\,Q^{\mathrm{c}}_{\mathrm{p}}$. With the best reported intrinsic quality factors, about $10^{8}$~\cite{Gao2022}, the scaling above then calls for $Q^{\mathrm{c}}_{\mathrm{p}} \lesssim 10^{6}$ and $\Upsilon \approx 6\times10^{10}\,\mathrm{s^{-1}}$. The third is detuning of a ring mode from its input carrier. The signal and pump must stay within a small fraction of their linewidths: $G_1$ drops by $0.01$ at $|\Delta_{\mathrm{s}}|\tau_{\mathrm{s}} = 0.08$ or $|\Delta_{\mathrm{p}}|\tau_{\mathrm{p}} = 0.07$, and by $0.05$ at $0.18$ or $0.16$, that is, at about $1.5$\,MHz for the signal and $0.14$\,MHz for the pump with the parameters of Table~\ref{tab:device}. A detuned signal loses part of its $\pi$ phase on the pump-off path, which lowers $F_{\mathrm{CZ}}$, and a detuned pump loads the ring less completely, which lowers $|a_1|^2$. The SF mode is far less critical: because $\Upsilon$ exceeds its linewidth about $25$ times, $G_1$ drops by $0.01$ only at $|\Delta_{\mathrm{f}}| \approx 0.45\,\Upsilon$, about $40$\,MHz. The triangle gate behaves similarly in all three tests. An experiment therefore needs a strong nonlinear coupling, an intrinsic quality factor well above the pump coupling quality factor, and signal and pump lasers locked to their resonances; the triple-resonance condition is comparatively easy to meet.

\textit{Operation with a superposed control photon.} A C-Phase gate must also
act on a control photon in a superposition of absent and present. In both
branches of this superposition the signal acquires the expected phase. For
the best gate of Table~\ref{tab:top10single}, the pump-present signal, projected on the pump-alone output, matches the input with fidelity $0.974$ and phase $0$, and the pump-absent output
carries a uniform $\pi$ phase. The pump-absent output, however, differs in
two ways. It arrives later, by $14$\,ns at its center, because the signal is
stored in the ring. And it is time-reversed: a pulse matched to the cavity is
absorbed completely and re-emitted as a decaying exponential, so it matches
the reversed input with fidelity $0.99$ but the input itself with only
$0.51$. For a symmetric signal the reversal costs little: for a $12$\,ns
triangle signal, the shifted pump-absent output matches the pump-present one
with fidelity $0.83$ ($0.98$ for a $42$\,ns Gaussian signal at
$Q_{\mathrm{p}}/Q_{\mathrm{s}} = 30$). $G_1$ does not
see these differences, because Eqs.~\eqref{eq:oon} and \eqref{eq:ooff} align
and orient each branch separately. They matter because they differ between
the branches. The arrival time and shape then record whether the pump was
present, which entangles the signal with the control and removes the
coherence that the gate acts on. The control keeps a fraction of its
coherence equal to the overlap of the two branch outputs on a common clock,
which is $1$ for an ideal gate. This overlap is $0.14$ for the best gate
($0.20$ for the $12$\,ns triangle signal); undoing the delay alone raises it
to $0.71$, and undoing the delay and the reversal to $0.96$. The delay is the
storage time of the ring, which approaches $4\tau_{\mathrm{s}} = 33$\,ns for
long pulses; the transmission formula of a lossless all-pass ring reproduces the
simulated delays to within $2$\,ns. Because the $\pi$ phase, the delay and the
reversal all come from the same resonance, a fixed delay line cannot remove
the difference.

The branch mismatch, a form of the wave-packet distortion that limits gates between
traveling photons~\cite{Shapiro2006,GeaBanacloche2010,Heuck2020}, can be
addressed in three ways. A signal long compared with the delay, held within a
longer-lived pump, makes the two arrival times overlap: at fixed
$\Upsilon\tau_{\mathrm{s}}$, raising $Q_{\mathrm{p}}/Q_{\mathrm{s}}$ from $10$
to $30$ raises the best overlap among the gates we tested with $G_1 \gtrsim 0.8$ from $0.50$ (a
$28$\,ns Gaussian signal) to $0.69$ (a $42$\,ns one), at $G_1 = 0.86$, and a
ratio near $100$ would bring it close to one, as for other gates that approach
the ideal only with spectrally narrow photons~\cite{BrodCombes2016}. Dynamically
coupled cavities, which store and re-emit photons in their incoming
shape~\cite{Heuck2020,Krastanov2021}, could release the signal after the same
storage time and in the same temporal shape in both branches. The optical-path form of the QZB
gate~\cite{HuangKumar2012JSTQE} sends the two branches to different ports, where
a fixed delay line can equalize them before recombination.

\section{Conclusion and Outlook}
\label{sec:conclusion}

We have presented a design algorithm that turns the sensitivity of the QZB C-Phase gate to its input pulses into a solvable design
problem. Given the resonator parameters, an ML surrogate trained
on exact two-photon simulations screens $306{,}735$ pulse configurations, and
every candidate it proposes is verified, ranked, and checked for convergence
with the exact simulator. The search needs about $13{,}200$ exact simulations
and about $6$ CPU core-hours, about $30$ times less computation than exhaustive
simulation.

For a lithium niobate microring, the search shows that, within the pulse
library studied, an exponentially rising pump matched to the cavity decay is
required for high performance. The remaining parameters follow simple rules in units of the cavity lifetimes (Sec.~\ref{sec:results}). The best gate reaches $G_1 = 0.895$, improving on the cavity-matched pulses of Ref.~\cite{PhysRevLett.110.223901} ($G_1 = 0.82$, computed here with the parameters of Table~\ref{tab:device}), and leaves the photons nearly unentangled in time; the remaining error comes mainly from the pump-off
path. A control photon in superposition sets one further condition: the
signal must leave at the same time and in the same shape in both branches.
Because the ring delays the unblocked signal by up to $4\tau_{\mathrm{s}}$ and
re-emits a cavity-matched signal time-reversed, the present top gates keep
only $14$--$20\%$ of the control coherence. Longer signals with a longer-lived pump
restore it: at $Q_{\mathrm{p}}/Q_{\mathrm{s}} = 30$ the control keeps $69\%$,
and gates with near-unit coherence call for a ratio of order $100$.
Dynamically coupled cavities~\cite{Heuck2020} and an optical-path form of the
gate~\cite{HuangKumar2012JSTQE} offer two further routes
(Sec.~\ref{sec:results}).

Four requirements separate this design from an experiment. The largest is the nonlinear coupling: the gate
needs $\Upsilon\tau_{\mathrm{s}} \gtrsim 2.5$, and the coupling reported for
a quasi-phase-matched lithium niobate microring,
$g = 9.1\times10^{6}\,\mathrm{s^{-1}}$~\cite{Chen2021PRApplied}, is $67$ times
smaller than the $\Upsilon = 6.1\times10^{8}\,\mathrm{s^{-1}}$ assumed here. The others are intrinsic loss, which requires $Q^{\mathrm{i}} \gtrsim 100\,Q^{\mathrm{c}}_{\mathrm{p}}$; the signal and pump lasers, which must stay within about $0.07$ linewidths of their resonances (about $1.5$ and $0.14$\,MHz here); and the timing of the two signal paths, which favors a larger ratio $Q^{\mathrm{c}}_{\mathrm{p}}/Q^{\mathrm{c}}_{\mathrm{s}}$. With today's intrinsic quality factors, the loss condition and the coupling condition combine: a pump coupling quality factor near $10^{6}$ and $\Upsilon \approx 6\times10^{10}\,\mathrm{s^{-1}}$.

Beyond a single gate, a circuit requires the gate to be cascadable, so that its
outputs can drive the next gate, and to support fan-out, so that one control
photon can act on several signals in turn~\cite{Keyes1985,Miller2010}.
In proposals for deterministic photon--photon gates, cascading requires the
photons to leave each gate in the same temporal mode in which they
entered~\cite{Heuck2020,Krastanov2021}. In its present form, the QZB gate
supports neither, because its outputs no longer have the shapes that its
inputs require. The pump enters as an exponentially rising pulse but leaves as
a decaying exponential, its own time-reversed copy, whether or not the signal
is present (Fig.~\ref{fig:fig4}). A pump that leaves one ring therefore cannot
serve as the pump of the next without being reshaped. The signal leaves with a
shape and arrival time that depend on the path it took, and the design rules
call for a pump about three to twelve times longer than the signal, so a photon that
leaves one gate as the signal is also mismatched to the pump role of the next.
Each microring must therefore be followed by a temporal-mode reshaper that
returns both photons to the input shapes and timing that the next gate expects. Such a reshaper must act on single photons with low loss and without
measuring them. One candidate is quantum frequency conversion in a
$\chi^{(2)}$ waveguide driven by a tailored pump, which can reshape
temporal modes selectively without significant loss or
decoherence~\cite{Kowligy2014}, and which has been used to reshape
exponentially decaying pulses into near-Gaussian ones and back without
changing their wavelength~\cite{Manurkar2017}. Dynamically coupled cavities
that absorb and re-emit a photon in a chosen temporal mode are another
candidate. Designing this reshaper together with the gate,
and quantifying how errors accumulate over a chain of reshaped gates, is the
natural next step toward scalable photonic logic based on QZB. Because the algorithm needs only the device parameters as input, it
can be applied directly to this problem, as well as to other resonators and
other blockade-based gates.

\section*{Data and code availability}
The exact two-photon simulator, the surrogate-assisted search and the data that support the findings of this article are openly available at \url{https://github.com/chitravadlamani/EngineeringDeterminismInQuantumZenoGates}. The data comprise the scores of every exactly simulated configuration (test set, training set, shortlist, exhaustive and fine local sweeps, convergence runs and the independent repeat), the fine sweep around the best symmetric pump, and the nonlinear-coupling, intrinsic-loss and detuning analyses of Sec.~\ref{sec:results}. The code is a single Jupyter notebook (Python~3.10 or later, with NumPy, SciPy, pandas, scikit-learn and Matplotlib) that produces every table and simulated figure; each simulation stage writes its results to disk and resumes where it stopped. A full run takes about $10$ hours on a laptop (about $6$ CPU core-hours of simulation for the search), a re-run from the stored results about $30$ minutes, and a quick mode checks an installation in under an hour.

\appendix

\section{Derivation of the Equations of Motion}
\label{app:eom-cphase}

Here we derive the equations of motion for the six amplitudes of the two-photon state of the QZB C-Phase gate. The gate uses a single bus coupled to the ring at the point $z = 0$, so each field has only one propagating mode on the bus.

\subsection{Hamiltonian and general state}

The system is described by the effective real-space Hamiltonian \cite{PhysRevLett.110.223901}
\begin{align}
    \hat H &= \sum_{\mu = s,p,f} \Big[
      \hbar\omega_\mu\, \hat c^\dagger_\mu \hat c_\mu \nonumber\\
    &\quad + \int\! dz\, \hat A^\dagger_\mu(z)\,
      \hbar\big(\omega_\mu - i v_g \partial_z\big) \hat A_\mu(z) \nonumber\\
    &\quad + \hbar\,\Omega_\mu \!\int\! dz\, \delta(z)
      \big( \hat A^\dagger_\mu(z)\, \hat c_\mu
      + \hat A_\mu(z)\, \hat c^\dagger_\mu \big) \Big] \nonumber\\
    &\quad + \hbar\big( \Upsilon\, \hat c_s \hat c_p \hat c^\dagger_f
      + \Upsilon^{*}\, \hat c^\dagger_s \hat c^\dagger_p \hat c_f \big),
\label{eq:hamiltonian-cphase}
\end{align}
where
\begin{equation}
    \Omega_\mu = \sqrt{\frac{v_g\,\omega_\mu}{Q^{c}_\mu}}
\end{equation}
is the bus--ring coupling constant of mode $\mu$. The bus field is
discontinuous at the coupler, and the field multiplying $\delta(z)$ is taken
as the mean of its values just before and after it,
$\hat A_\mu(0) = [\hat A_\mu(0^-) + \hat A_\mu(0^+)]/2$~\cite{ShenFan2009}.
This gives the input--output relation
$\hat A_\mu(0^+) = \hat A_\mu(0^-) - i(\Omega_\mu/v_g)\,\hat c_\mu$, and an
empty ring then loses energy at the rate
$\Omega_\mu^2/v_g = \omega_\mu/Q^{c}_\mu \equiv 1/\tau_\mu$, so
$\tau_\mu = Q^{c}_\mu/\omega_\mu$ is the lifetime used in the main text.
In the simulator, each time step $dt$ exchanges amplitude between bus and
ring through a rotation with $\sin^2\theta_\mu = 1 - e^{-dt/\tau_\mu}$, which
reproduces this decay exactly for any step size. The first two terms are the free energy of the ring modes and of the bus fields, the third term moves photons between the bus and the ring at $z = 0$, and the last term describes SFG in the ring.

The input contains one signal photon and one pump photon. The Hamiltonian conserves this content: the coupling terms only move a photon between the bus and the ring, and the SFG term only converts a signal--pump pair in the ring into one SF photon, and back. The most general state in this subspace is therefore
\begin{align}
    \ket{\psi(t)} &= \Big[
      \iint\! dz\, dz'\, \phi_{sp}(z,z',t)\,
      \hat A^\dagger_s(z)\, \hat A^\dagger_p(z') \nonumber\\
    &\quad + \int\! dz\, \phi_f(z,t)\, \hat A^\dagger_f(z) \nonumber\\
    &\quad + \int\! dz\, \phi_s(z,t)\, \hat A^\dagger_s(z)\, \hat c^\dagger_p \nonumber\\
    &\quad + \int\! dz\, \phi_p(z,t)\, \hat A^\dagger_p(z)\, \hat c^\dagger_s \nonumber\\
    &\quad + \epsilon_{sp}(t)\, \hat c^\dagger_s \hat c^\dagger_p
      + \epsilon_f(t)\, \hat c^\dagger_f \Big] \ket{\mathrm{0}} .
\label{eq:state-cphase}
\end{align}
The six amplitudes describe where the photons are:
$\phi_{sp}(z,z',t)$ has the signal at $z$ and the pump at $z'$, both on the bus;
$\phi_f(z,t)$ has the SF photon on the bus;
$\phi_s(z,t)$ has the signal on the bus and the pump in the ring;
$\phi_p(z,t)$ has the pump on the bus and the signal in the ring;
$\epsilon_{sp}(t)$ has both photons in the ring;
and $\epsilon_f(t)$ has the SF photon in the ring.

We apply the Schr\"odinger equation
\begin{equation}
    \partial_t \ket{\psi(t)} = -\frac{i}{\hbar}\, \hat H \ket{\psi(t)}
    \label{eq:schrodinger-cphase}
\end{equation}
to the state of Eq.~\eqref{eq:state-cphase}. The left side contains the time derivatives of the six amplitudes. To evaluate the right side, we use the commutation relations
\begin{align}
    [\hat c_\mu, \hat c^\dagger_\nu] &= \delta_{\mu\nu}, \\
    [\hat A_\mu(z), \hat A^\dagger_\nu(z')] &= \delta_{\mu\nu}\,\delta(z-z'), \\
    [\hat c_\mu, \hat A^\dagger_\nu(z)] &= 0,
\end{align}
together with $\hat c_\mu \ket{\mathrm{0}} = 0$ and $\hat A_\mu(z)\ket{\mathrm{0}} = 0$.

\subsection{Action of the Hamiltonian on the state}

Each part of $\hat H$ acts on the state in a simple way.

\paragraph{Free evolution.} The free part does not move any photon. It multiplies each term of the state by its frequency and makes the photons on the bus propagate. A photon in the ring mode $\mu$ contributes $\hbar\omega_\mu$, and a photon on the bus contributes $\hbar(\omega_\mu - i v_g \partial_z)$ acting on its coordinate. For example, the term with amplitude $\phi_s$ has the signal on the bus and the pump in the ring, so the free part gives
\begin{equation}
    \hbar\big[(\omega_s + \omega_p) - i v_g \partial_z\big]\, \phi_s(z,t).
\end{equation}
In the same way, all four terms that contain one signal photon and one pump photon carry the frequency $\omega_s + \omega_p$, and the two terms that contain the SF photon carry the frequency $\omega_f$.

\paragraph{Bus--ring coupling.} Each coupling term moves one photon between the bus and the ring at the coupling point $z = 0$. It therefore connects two amplitudes that differ only in the location of one photon. As an example, consider the pump coupling acting on the $\phi_s$ term, in which the pump is in the ring:
\begin{align}
    &\hbar\Omega_p \int\! dz'\, \delta(z')\, \hat A^\dagger_p(z')\, \hat c_p
      \nonumber\\
    &\quad \times \int\! dz\, \phi_s(z,t)\, \hat A^\dagger_s(z)\,
      \hat c^\dagger_p \ket{\mathrm{0}} \nonumber\\
    &= \hbar\Omega_p \iint\! dz\, dz'\, \delta(z')\, \phi_s(z,t)\,
      \hat A^\dagger_s(z)\, \hat A^\dagger_p(z') \ket{\mathrm{0}} .
\end{align}
The pump photon is moved from the ring to the bus at $z' = 0$. The result has the same form as the $\phi_{sp}$ term of the state, so it appears as the source $-i\Omega_p\,\delta(z')\,\phi_s(z,t)$ in the equation for $\phi_{sp}$. The Hermitian-conjugate part does the reverse. Acting on the $\phi_{sp}$ term, it moves the pump photon from the bus at $z' = 0$ into the ring:
\begin{align}
    &\hbar\Omega_p \int\! dz''\, \delta(z'')\, \hat c^\dagger_p\, \hat A_p(z'')
      \nonumber\\
    &\quad \times \iint\! dz\, dz'\, \phi_{sp}(z,z',t)\,
      \hat A^\dagger_s(z)\, \hat A^\dagger_p(z') \ket{\mathrm{0}} \nonumber\\
    &= \hbar\Omega_p \int\! dz\, \phi_{sp}(z,0,t)\,
      \hat A^\dagger_s(z)\, \hat c^\dagger_p \ket{\mathrm{0}} .
\end{align}
This appears as the source $-i\Omega_p\,\phi_{sp}(z,0,t)$ in the equation for $\phi_s$. All other bus--ring couplings act in the same way. Table~\ref{tab:couplings-cphase} lists the pairs of amplitudes that each coupling connects.

\begin{table}[tb]
\caption{Pairs of amplitudes connected by each coupling term of the C-Phase Hamiltonian.}
\label{tab:couplings-cphase}
\small
\begin{tabular*}{\columnwidth}{@{\extracolsep{\fill}}lll@{}}
\toprule
Coupling & Photon moved & Amplitudes connected \\
\midrule
$\Omega_{s}$ & Signal & $\phi_{sp} \leftrightarrow \phi_{p}$, \; $\phi_{s} \leftrightarrow \epsilon_{sp}$ \\
$\Omega_{p}$ & Pump & $\phi_{sp} \leftrightarrow \phi_{s}$, \; $\phi_{p} \leftrightarrow \epsilon_{sp}$ \\
$\Omega_{f}$ & SF photon & $\phi_{f} \leftrightarrow \epsilon_{f}$ \\
$\Upsilon$ & SFG in the ring & $\epsilon_{sp} \leftrightarrow \epsilon_{f}$ \\
\bottomrule
\end{tabular*}
\end{table}

\paragraph{SFG interaction.} The SFG part acts only on the two terms in which the photons are in the ring. It converts the signal and pump photons in the ring into one SF photon, and back:
\begin{align}
    \hbar\Upsilon\, \hat c_s \hat c_p \hat c^\dagger_f \;
      \epsilon_{sp}\, \hat c^\dagger_s \hat c^\dagger_p \ket{\mathrm{0}}
      &= \hbar\Upsilon\, \epsilon_{sp}\, \hat c^\dagger_f \ket{\mathrm{0}}, \\
    \hbar\Upsilon^{*}\, \hat c^\dagger_s \hat c^\dagger_p \hat c_f \;
      \epsilon_{f}\, \hat c^\dagger_f \ket{\mathrm{0}}
      &= \hbar\Upsilon^{*}\, \epsilon_{f}\, \hat c^\dagger_s \hat c^\dagger_p \ket{\mathrm{0}} .
\end{align}
It gives zero on every other term of the state, because those terms do not have both the signal and the pump photon, or the SF photon, in the ring.

\subsection{Equations of motion}

We now collect, on both sides of Eq.~\eqref{eq:schrodinger-cphase}, the coefficients of each of the six terms of the state. This gives a closed set of equations for the six amplitudes:
\begin{align}
\partial_t \phi_{sp} &= -i(\omega_s{+}\omega_p)\phi_{sp}
 - v_g(\partial_{z}{+}\partial_{z'})\phi_{sp} \nonumber\\
 &\quad - i\Omega_p\,\delta(z')\,\phi_{s}(z,t) \nonumber\\
 &\quad - i\Omega_s\,\delta(z)\,\phi_p(z',t), \label{eq:eomc-first}\\
\partial_t \phi_{s} &= -i(\omega_s{+}\omega_p)\phi_{s}
 - v_g\partial_z \phi_{s} \nonumber\\
 &\quad - i\Omega_s\,\delta(z)\,\epsilon_{sp}
 - i\Omega_p\,\phi_{sp}(z,0,t), \\
\partial_t \phi_{p} &= -i(\omega_s{+}\omega_p)\phi_{p}
 - v_g\partial_z \phi_{p} \nonumber\\
 &\quad - i\Omega_p\,\delta(z)\,\epsilon_{sp}
 - i\Omega_s\,\phi_{sp}(0,z,t), \\
\partial_t \phi_f &= -i\omega_f \phi_f - v_g\partial_z \phi_f
 - i\Omega_f\,\delta(z)\,\epsilon_f, \\
\partial_t \epsilon_{sp} &= -i(\omega_s{+}\omega_p)\epsilon_{sp}
 - i\Omega_s\,\phi_{s}(0,t) \nonumber\\
 &\quad - i\Omega_p\,\phi_{p}(0,t)
 - i\Upsilon^{*}\epsilon_f, \\
\partial_t \epsilon_{f} &= -i\omega_f \epsilon_f - i\Omega_f\,\phi_f(0,t)
 - i\Upsilon\,\epsilon_{sp}.
\label{eq:eomc}
\end{align}
In these equations, an amplitude with an argument set to zero is evaluated at the ring. For example, $\phi_{sp}(z,0,t)$ is the amplitude for the signal at position $z$ on the bus and the pump at the coupling point. Each equation contains three kinds of terms: the oscillation at the carrier frequency, the propagation along the bus at the group velocity $v_g$, and the exchange with the neighboring amplitudes of Table~\ref{tab:couplings-cphase}. Each coupling appears twice, once in each direction and with the same constant, as required for a Hermitian Hamiltonian.

\subsection{Rotating frame}

All terms with one signal photon and one pump photon oscillate at the frequency $\omega_s + \omega_p$, and the two SF terms oscillate at $\omega_f$. We remove this fast oscillation by writing
\begin{align}
    \phi_j &= \tilde\phi_j\, e^{-i(\omega_s+\omega_p)t}, \qquad
    \epsilon_{sp} = \tilde\epsilon_{sp}\, e^{-i(\omega_s+\omega_p)t}, \nonumber\\
    \phi_f &= \tilde\phi_f\, e^{-i\omega_f t}, \qquad
    \epsilon_f = \tilde\epsilon_f\, e^{-i\omega_f t},
    \label{eq:rotframe-cphase}
\end{align}
where $\phi_j$ stands for any of the three amplitudes $\phi_{sp}$, $\phi_{s}$, and $\phi_{p}$, and the amplitudes with a tilde vary slowly in time. The time derivative of each amplitude then becomes, for example,
\begin{align}
    \partial_t \phi_{s} &= \big[\partial_t \tilde\phi_{s}
      - i(\omega_s{+}\omega_p)\,\tilde\phi_{s}\big]\,
      e^{-i(\omega_s+\omega_p)t} ,
\end{align}
and the second term cancels the carrier term on the right side of the corresponding equation of motion. The SFG process is resonant, $\omega_f = \omega_s + \omega_p$, so the two exponential factors in Eq.~\eqref{eq:rotframe-cphase} are equal. The same factor then multiplies every term of every equation, including the terms that couple $\epsilon_{sp}$ and $\epsilon_f$, and it can be divided out. We obtain
\begin{align}
\partial_t \tilde\phi_{sp} &= - v_g(\partial_{z}{+}\partial_{z'})\tilde\phi_{sp}
 - i\Omega_p\,\delta(z')\,\tilde\phi_{s}(z,t) \nonumber\\
 &\quad - i\Omega_s\,\delta(z)\,\tilde\phi_p(z',t), \label{eq:eomcrot-first}\\
\partial_t \tilde\phi_{s} &= - v_g\partial_z \tilde\phi_{s}
 - i\Omega_s\,\delta(z)\,\tilde\epsilon_{sp} \nonumber\\
 &\quad - i\Omega_p\,\tilde\phi_{sp}(z,0,t), \\
\partial_t \tilde\phi_{p} &= - v_g\partial_z \tilde\phi_{p}
 - i\Omega_p\,\delta(z)\,\tilde\epsilon_{sp} \nonumber\\
 &\quad - i\Omega_s\,\tilde\phi_{sp}(0,z,t), \\
\partial_t \tilde\phi_f &= - v_g\partial_z \tilde\phi_f
 - i\Omega_f\,\delta(z)\,\tilde\epsilon_f, \\
\partial_t \tilde\epsilon_{sp} &= - i\Omega_s\,\tilde\phi_{s}(0,t)
 - i\Omega_p\,\tilde\phi_{p}(0,t) \nonumber\\
 &\quad - i\Upsilon^{*}\tilde\epsilon_f, \\
\partial_t \tilde\epsilon_{f} &= - i\Omega_f\,\tilde\phi_f(0,t)
 - i\Upsilon\,\tilde\epsilon_{sp}.
\label{eq:eomcrot}
\end{align}
These equations no longer contain the optical frequencies. What remains is the propagation of the photons along the bus at the group velocity $v_g$ and the exchange of amplitude at the ring. Equations~\eqref{eq:eomcrot-first}--\eqref{eq:eomcrot} are the equations that we solve numerically.

\section{Details of the ML Screen}\label{app:ml}

\begin{figure}[tb]
\centering
\includegraphics[width=\linewidth]{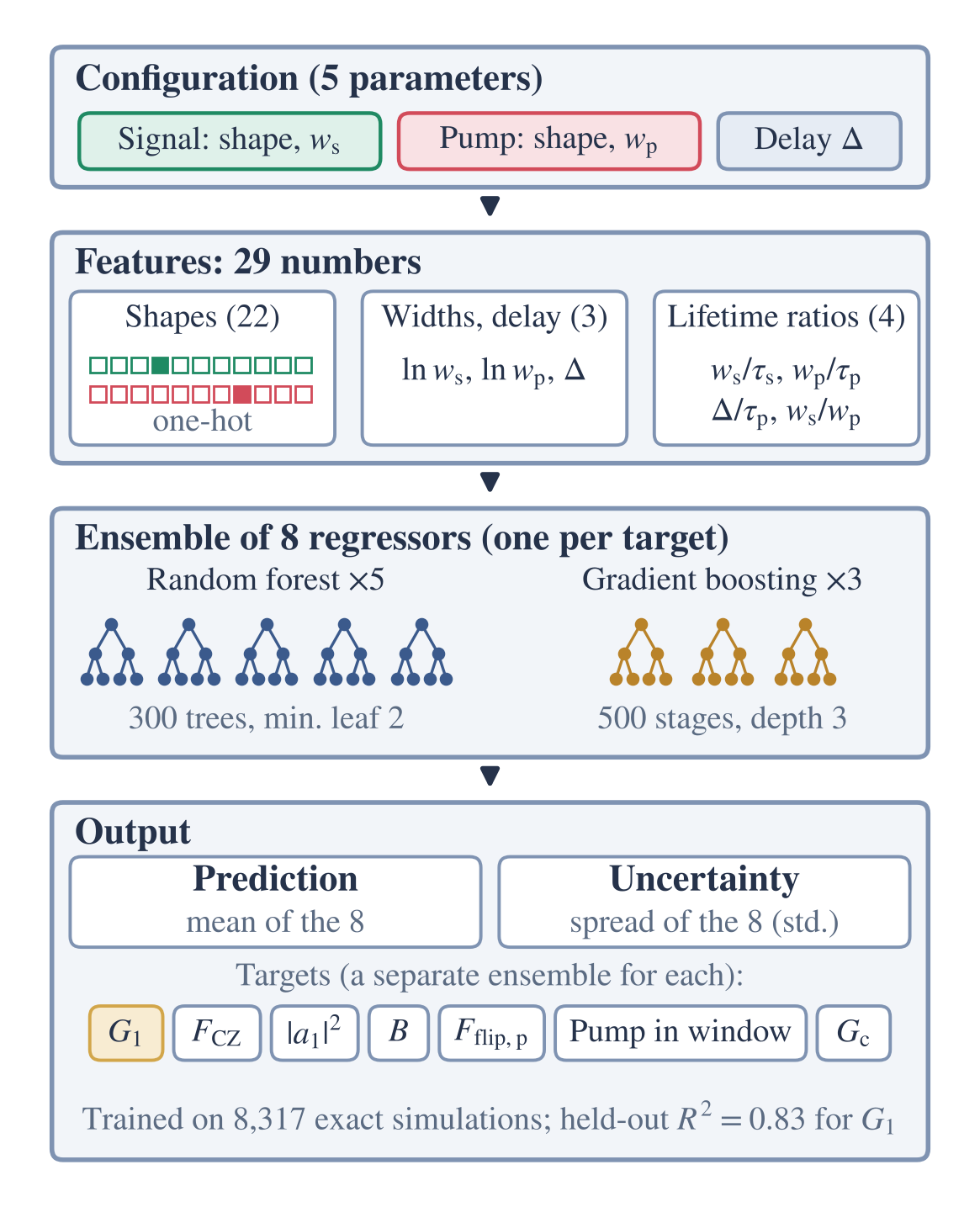}
\caption{\justifying Surrogate pipeline. Five pulse parameters are encoded as 29 features and passed to an eight-member tree ensemble (five random forests and three gradient-boosting models). The ensemble mean is the prediction, and its spread is the uncertainty.}
\label{fig:mlmodel}
\end{figure}

This appendix describes the surrogate model used in Sec.~\ref{sec:ml} (Fig.~\ref{fig:mlmodel}) in enough detail to reproduce it. The
idea is simple: the exact simulator is accurate but slow, so we train a fast model on a few thousand
simulator runs, let it point to the promising region of the parameter grid, and then check every candidate it
proposes with the exact simulator. The model only proposes; the simulator always has the last word, and every
number reported in Sec.~\ref{sec:results} comes from the simulator.

\subsection*{B.1 Inputs and outputs}

\textit{What the model sees.}\quad
A configuration is five choices: the signal shape, the signal width parameter
$w_{\mathrm{s}}$, the pump shape, the pump width parameter $w_{\mathrm{p}}$
(Sec.~\ref{sec:space}), and the delay between them. There are $11$ shapes for each pulse (Gaussian, sech, super-Gaussian,
exponentially rising, exponentially falling, cavity-like exponential, Lorentzian, triangle, asymmetric, double-peak and
square), $15$ signal widths $w_{\mathrm{s}}$ ($5$--$400$\,ns), $13$ pump widths $w_{\mathrm{p}}$ ($50$--$2000$\,ns) and $13$ delays
($-25$ to $600$\,ns), giving $11\times15\times11\times13\times13=306{,}735$ configurations on the search grid.

The model receives $29$ numbers per configuration, listed in Table~\ref{tab:features}. The shape names are
\emph{one-hot} encoded (a row of $11$ zeros and ones, with a single one marking the chosen shape) because
shapes have no natural ordering: sech is not ``between'' Gaussian and square. The four ratio features (the last two feature groups in Table~\ref{tab:features}) are redundant in principle, since they can be computed from the other inputs, but the physics depends on a pulse length
\emph{relative to the cavity lifetime} ($\tau_{\mathrm{s}}=8.22$\,ns, $\tau_{\mathrm{p}}=82.2$\,ns), and giving the model these ratios
directly saves it from having to learn those constants.

\begin{table}[tb]
\centering
\caption{Input features of the surrogate.}
\label{tab:features}
\begin{tabular}{lcl}
\hline
Feature group & Count & Content \\
\hline
Signal shape, one-hot & 11 & which of the 11 families \\
Pump shape, one-hot & 11 & which of the 11 families \\
Log widths & 2 & $\ln w_{\mathrm{s}}$, $\ln w_{\mathrm{p}}$ \\
Delay & 1 & $\Delta t$ (ns) \\
Ratios to cavity lifetimes & 3 & $\Delta t/\tau_{\mathrm{p}}$, $w_{\mathrm{p}}/\tau_{\mathrm{p}}$, $w_{\mathrm{s}}/\tau_{\mathrm{s}}$ \\ 
Signal-to-pump length & 1 & $w_{\mathrm{s}}/w_{\mathrm{p}}$ \\
\hline
Total & 29 & \\
\hline
\end{tabular}
\end{table}

\textit{What the model predicts.}\quad
One separate model is trained for each of seven quantities computed by the simulator: the single-gate score
$G_1$, the C-Phase fidelity $F_{\mathrm{CZ}}$, the blockade strength $B$, the Schmidt weight
$|a_1|^2$, the pump-flip fidelity $F_{\mathrm{flip,p}}$ (the overlap of the pump sent alone with its input, forward or time-reversed, whichever is larger), the fraction of the pump that is inside the simulation
window, and a companion score $G_{\mathrm{c}} = G_1 F_{\mathrm{flip,p}}$, used only when choosing training points (see B.3). The one that
drives the search is $G_1$; the others are used to check and interpret the predictions.

\subsection*{B.2 The model}

\textit{An ensemble of trees.}\quad
For each target the model is a group of eight regressors trained on the same data: five random forests
(300 trees each, minimum leaf size 2, 60\% of the features tried at each split) and three gradient-boosted
models (500 stages, depth 3, learning rate 0.04, 80\% of the data used per stage). Each member is initialized with a different random seed. We use tree models rather than neural networks because the training set is small
(about $8{,}000$ points), most inputs are categorical, and trees need no input scaling or tuning here.

\textit{Prediction and uncertainty.}\quad
The \emph{mean} of the eight predictions is the model's estimate. The \emph{spread} (standard deviation) of the
eight predictions is its uncertainty: where the members agree the model has seen similar configurations, and
where they disagree it is extrapolating. This spread is not a calibrated error bar, but it reliably flags
regions where the model is guessing. We use it in two places: to choose which new training points to simulate
(B.3), and to build a second, more optimistic shortlist (B.5).

\subsection*{B.3 Building the training set}

\textit{Test set first.}\quad
Before any training, $1{,}000$ configurations are drawn at random and simulated. These form the held-out
test set. They are never used for training, and any later training point that coincides with a test
configuration is removed.

\textit{Random start.}\quad
The first $6{,}000$ training configurations are drawn at random. Durations are sampled log-uniformly (equal numbers per factor of two rather than per nanosecond), over $w_{\mathrm{s}} = 10$--$400$\,ns and $w_{\mathrm{p}} = 50$--$2000$\,ns, and the delay uniformly over $-50$ to $600$\,ns. Sampling is done over the
continuous ranges, not on the search grid, so the model does not simply memorize grid points. The
configuration of Ref.~\cite{PhysRevLett.110.223901} (exponentially rising, $w = 11.4$/$114$\,ns, that is, rise times equal to
$\tau_{\mathrm{s}}$ and $\tau_{\mathrm{p}}$, zero delay) is always included.

\textit{Why active learning.}\quad
Working gates are extremely rare: none of $3{,}499$ random configurations in two independent draws reaches $G_1>0.8$, so such gates fill less than $0.1\%$ of the space ($95\%$ confidence). A purely random training set
therefore contains only a handful of good examples, and a model trained on it knows what failure looks like but
not what success looks like. We fix this with four rounds of \emph{active learning}. In each round the current
model is applied to $30{,}000$ fresh random candidates, and $600$ of them are simulated and added to the
training set in three equal parts:
\begin{itemize}
\item \textbf{Exploit} ($200$): the candidates with the highest predicted score. This adds examples in the
region that matters.
\item \textbf{Explore} ($200$): the candidates where the eight members disagree most. This adds examples
where the model is least sure, so it does not miss a good region it has never looked at.
\item \textbf{Random} ($200$): fresh random configurations. This is a control. Exploit and explore points are
not representative of the whole grid, and a model trained only on them would look good where it was sampled
and be wrong elsewhere. The random third keeps the training set partly representative.
\end{itemize}
The selection ranks candidates by the larger of the predicted $G_1$ and the predicted companion score ($G_{\mathrm{c}}$, which lies within $1\%$ of $G_1$ for most gates with
$G_1 > 0.8$ and within $8\%$ for all). Rounds are cumulative: after the four rounds the training
set holds $8{,}317$ unique configurations (the initial $6{,}000$ plus $4\times600$, less duplicates and
test-set overlaps). Training labels use a coarser simulator grid step ($dz = 6$\,ns) to keep the cost
manageable; all reported results are re-computed at finer steps.

\subsection*{B.4 How well does it work?}

Table~\ref{tab:mlacc} gives the accuracy on the $1{,}000$ held-out configurations. $R^2=1$ is a perfect
prediction and $R^2=0$ is no better than always guessing the average. MAE is the mean absolute error.

\begin{table}[tb]
\centering
\caption{Accuracy of the surrogate on the held-out test set (seed 20260912).}
\label{tab:mlacc}
\begin{tabular}{lcc}
\hline
Target & $R^2$ & MAE \\
\hline
$G_1$ & 0.827 & 0.030 \\
$F_{\mathrm{CZ}}$ & 0.814 & 0.045 \\
Blockade $B$ & 0.766 & 0.162 \\
$|a_1|^2$ & 0.865 & 0.044 \\
$F_{\mathrm{flip,p}}$ & 0.998 & 0.006 \\
Pump in window & 0.895 & 0.038 \\
\hline
\end{tabular}
\end{table}

Table~\ref{tab:learning} shows how $R^2$ for $G_1$ grows with the number of training configurations. It is still
rising slowly at $8{,}000$ points, so more data would help, but with diminishing returns: doubling the data
from $4{,}000$ to $8{,}000$ gains $0.04$.

\begin{table}[tb]
\centering
\caption{Learning curve for $G_1$.}
\label{tab:learning}
\begin{tabular}{rcrc}
\hline
Training size & $R^2$ ($G_1$) & Training size & $R^2$ ($G_1$) \\
\hline
250 & 0.492 & 2000 & 0.744 \\
500 & 0.572 & 4000 & 0.787 \\
1000 & 0.709 & 8000 & 0.823 \\
\hline
\end{tabular}
\end{table}

\textit{What these numbers do and do not mean.}\quad
An $R^2$ of $0.83$ is good enough to \emph{find the right region} but not to \emph{rank configurations inside
it}. Among the $110$ distinct configurations that the surrogate placed in its two top-$100$ lists, only $22$
had a true $G_1$ above $0.8$, and within that group the predicted and true scores were essentially
uncorrelated ($r=0.20$). The surrogate therefore narrows $306{,}735$ configurations to a short list that
contains the good ones, and the exact simulator does the ranking.

We also tested whether another model could rank configurations inside the good region, using the
training set of the independent repeat (B.5): a logit target, separate models
for $P_{\mathrm{exit}}$, $|a_1|^2$ and $F_{\mathrm{CZ}}$, training weights that favor high $G_1$, and features in units of the cavity lifetimes. None ranks the $1{,}231$ good configurations ($G_1 > 0.7$, from the fine local sweep and the shortlist of the independent repeat) better than chance (Spearman $\rho \le 0.11$); the lifetime-based features only raise
$R^2$ on random test points from $0.74$ to $0.76$. The good gates differ by
about $0.01$ in $G_1$, as much as the $dz = 6$\,ns training labels change on
refinement. A local model fitted on part of the dense sweep does rank the
rest ($\rho = 0.94$), which is why the final ranking uses a dense local sweep.

\subsection*{B.5 From prediction to verified gates}

\begin{enumerate}
\item \textbf{Score the grid.} The trained ensemble predicts $G_1$ for all $306{,}735$ configurations in seconds.

\item \textbf{Two shortlists.} The top $100$ by predicted mean, and the top $100$ by mean plus one standard
deviation. The second list favors configurations where the model is uncertain but possibly high, which
protects against a good region the model underestimates. The two lists overlap, giving $110$ distinct
configurations.
\item \textbf{Exact check.} Every shortlisted configuration is re-simulated with the full two-photon
simulator at $dz = 4.5$\,ns, and its true $G_1$ is computed.
\item \textbf{Exhaustive sweep.} Because the surrogate cannot rank within the good region, we also
simulate every grid configuration in six signal/pump family pairs fixed in advance (all durations and
delays), $2{,}352$ configurations in total.
\item \textbf{Fine local sweep.} The grid steps near the optimum are coarse, so we sweep $1{,}160$
configurations around the best gates (five signal shapes, exponentially rising pump; steps of $0.5$--$2$\,ns
in signal FWHM, $6$\,ns in pump FWHM and $2.5$\,ns in delay) at $dz = 6$\,ns, and re-run at $dz = 1.5$\,ns the best $40$ together with the best $5$ of each signal shape ($60$ distinct configurations). A further $160$ configurations at still finer steps around the two best gates change $G_1$ by
less than $0.001$, so the final ranking does not rest on the model.
\item \textbf{Convergence.} The best gate of each signal shape is re-run at $dz = 3.0$, $2.0$ and
$1.5$\,ns; half the spread gives the error bars in Table~\ref{tab:top10single}. The best exponentially rising
and triangle gates of the finest sweep were also checked at $dz = 1.0$\,ns ($G_1 = 0.895$ and $0.876$).
\item \textbf{Independent repeat.} The pipeline is repeated with a new random seed and one third of the
training data ($500$ test, $2{,}000$ random and three active rounds of $300$). Its shortlist contains $31$
gates with $G_1 > 0.8$, all with an exponentially rising pump; its best is the $12$\,ns triangle gate that
also tops the original shortlist, and its surrogate again cannot rank within the good region ($r = 0.20$).
\end{enumerate}

\subsection*{B.6 Limitations}

\begin{itemize}
\item The surrogate is a screening tool. Its accuracy ($R^2\approx0.83$) is not enough to rank the final
candidates, which is why they are all verified with the exact simulator.
\item Because the training set is built from the model's own predictions, a good region the model never
suggests would be missed. The explore and random thirds, the mean-plus-spread shortlist and the independent
second seed reduce this risk but cannot remove it.
\item The search covers a fixed grid of $11$ shapes, $15$ signal and $13$ pump durations and $13$ delays.
Beyond it, only the region around the best gates was refined (B.5); other shapes, durations and delays were not explored.
\item The blockade of a single configuration changes by up to a factor of $1.7$ between $dz = 6$ and
$4.5$\,ns (median $1.03$ for $B > 10$), so surrogate labels of $B$ are used only for screening; the
thresholds of Sec.~\ref{sec:results} are the same at both steps.
\end{itemize}

\bibliography{qzb_refs}

\end{document}